\documentclass[a4paper,USenglish,cleveref,autoref,thm-restate]{lipics-v2021}

\hideLIPIcs

\nolinenumbers

\makeatletter
\long\def\arxiv@stripmetadata#1\ifx\@hideLIPIcs#2\@nil{%
  \def\endabstract{\ifx\@hideLIPIcs#2}}
\expandafter\arxiv@stripmetadata\endabstract\@nil
\makeatother

\usepackage{graphicx} 
\usepackage{amsmath}
\usepackage{amsthm}
\usepackage{amssymb}
\usepackage{mathtools}
\usepackage{xspace}
\usepackage{tikz}
\usepackage{comment}
\usetikzlibrary{graphs}
\usetikzlibrary{arrows.meta}
\usetikzlibrary{backgrounds}
\usetikzlibrary{decorations.pathmorphing}
\usetikzlibrary{fit}
\usetikzlibrary{shapes.geometric}
\usepackage{subcaption}

\definecolor{blueLink}{rgb}{0,0.2,0.8}
\hypersetup{colorlinks,linkcolor=blueLink,urlcolor=blueLink,citecolor=blueLink}

\crefname{observation}{Observation}{Observations}

\newcommand{\R}{\mathbb{R}}
\newcommand{\N}{\mathbb{N}}

\title{State Lower Bounds for Population Protocols}
\author{Gregor Bankhamer}{TU Berlin, Germany}{bankhamer@tu-berlin.de}{}{}

\author{Julien Dallot}{TU Berlin, Germany}{julien.dallot@tu-berlin.de}{}{}

\author{Robert Elsässer}{University of Salzburg, Austria}{elsa@cs.plus.ac.at}{}{}

\author{Stephan Felber}{University of Salzburg, Austria}{stephan.felber@plus.ac.at}{}{}

\author{Stefan Schmid}{TU Berlin, Germany}{stefan.schmid@tu-berlin.de}{}{}

\authorrunning{G.Bankhamer, J.Dallot, R.Elsässer, S.Felber and S.Schmid}
\Copyright{TODO}

\funding{G.B. and S.S. acknowledge support from the European Research Council (ERC) Proof of Concept project FortifyNet (grant 101287293). G.B., R.E. and S.F. acknowledge support from the Austrian
Science Fund (FWF) (project number DOI 10.55776/I5862).}

\begin{document}

\maketitle

\newcommand{\norm}[1]{\left\lVert#1\right\rVert}
\newcommand{\transit}[1]{\overset{#1}{\rightarrow}}
\newcommand{\wtransit}[1]{\overset{#1}{\rightsquigarrow}}
\newcommand{\zero}{\mathbf{0}}
\newcommand{\one}{\mathbf{1}}
\newcommand{\Z}{\mathbb{Z}}

\newcommand{\outp}{\text{out}}
\newcommand{\out}[1]{\outp{}(#1)}
\newcommand{\unit}[1]{\mathbf{e}_{#1}}
\newcommand{\vsum}[1]{\mathrm{sum}\left(#1\right)}
\newcommand{\HC}{\mathcal{H}}

\newcommand{\supp}[1]{\mathrm{supp}(#1)}
\newcommand{\tsupp}[1]{$2$-\mathrm{supp}(#1)}

\begin{abstract}
  Population protocols is a computational model in distributed computing where $n$ identical state machines, called agents, sequencially interact in pairs according to a (potentially adversarial) interaction scheduler.
  In this paper, we present a general-purpose lower-bound technique to determine a minimum number of states required to solve a given task.
  For a given protocol with too few states, our technique constructs an interaction schedule starting with a finite interaction prefix and followed by an infinite loop containing all possible interaction pairs; we then show that, against this schedule, the population either does not stabilize or presents an incorrect output.
  We thus enable for the first time to derive lower-bounds on the state complexity of population protocols strictly against the \emph{weakly fair scheduler} which requires that all interactions happen infinitely often.
  We apply our technique to two classic problems, threshold and partitioning, and derive new tight bounds for both problems: for threshold, we show a lower-bound of $\Omega(\log k)$ for any $k$ (where $k$ is the threshold), proving that the well-known doubling protocol is asymptotically optimal; for the partitioning problem, we show a lower-bound of $2k-1$ states (where $k$ is the number of partitions), proving that the simple tree-based protocol is exactly optimal when $k$ is a power of two.
  Our technique uses some of the concepts introduced in the work of Czerner, Esparza and Leroux (Distributed Computing 2023) who achieved the first lower-bound of $\Omega(\log \log k)$ for the threshold problem against the weaker \emph{globally fair scheduler}; in particular, as Czerner later presented a protocol that matches this bound for infinitely many values of $k$ (DISC 2024), our lower-bound of $\Omega(\log k)$ exhibits for the first time a separation between the two standard adversarial schedulers.
\end{abstract}

\section{Introduction}
\label{sec:intro}

Population protocols are a standard model of distributed computing introduced by Angluin et al.~\cite{AADFP2006} in 2006 where a population of all-identical state machines called \emph{agents} interact in pairs to solve a given task.
Originally designed to describe tiny sensors attached to a flock of birds, the model has since attracted considerable attention for its simplicity, the elegance of the solutions it admits, and its deep connections to other areas of distributed computing~\cite{EGL17,AAER2007}.
Population protocols also find concrete applications beyond sensor networks as they naturally model chemical reaction networks and biological processes~\cite{CC2012,CDSPCSS2013,SR2013}.

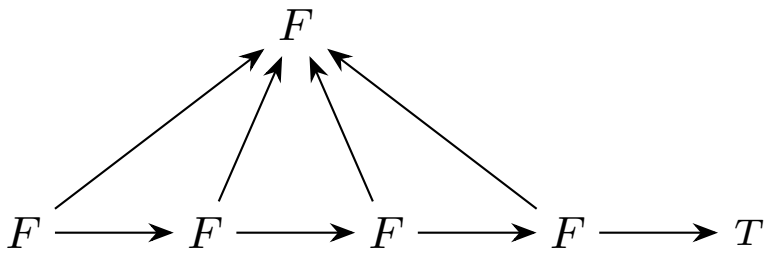
\begin{figure}[t]
  \centering
  \begin{subfigure}[t]{0.48\textwidth}
    \centering
    \begin{tikzpicture}[
      scale=0.5,
      state/.style={minimum size=4mm, inner sep=0pt},
      every edge/.style={draw, ->, -Stealth}
      ]
      \node[state]  (S1) at (0, 0)      {\footnotesize $F$};
      \node[state]  (S2) at (2.4, 0)    {\footnotesize $F$};
      \node[state]  (S4) at (4.8, 0)    {\footnotesize $F$};
      \node[state]  (S8) at (7.2, 0)    {\footnotesize $F$};
      \node[state] (S16) at (9.6, 0)   {\scriptsize $T$};
      \node[state] (S0) at (3.6, 2.75)    {\footnotesize $F$};
      \path (S1) edge (S2) (S2) edge (S4) (S4) edge (S8) (S8) edge (S16)
            (S1) edge (S0) (S2) edge (S0) (S4) edge (S0) (S8) edge (S0);
    \end{tikzpicture}
    \caption{
      States and transitions of the doubling protocol (initial idea in~\cite{BEJ2018}, concretely presented in~\cite{DBLP:conf/csr/Kozachinskiy22}) deciding whether the population has at least $k = 16$ agents.
      This protocol has $6$ states, agents start in the left-most node.
      The letter in each node is the output of the corresponding state, $F$ stands for false and $T$ stands for true.
    }
    \label{fig:doubling-protocol}
  \end{subfigure}
  \hfill
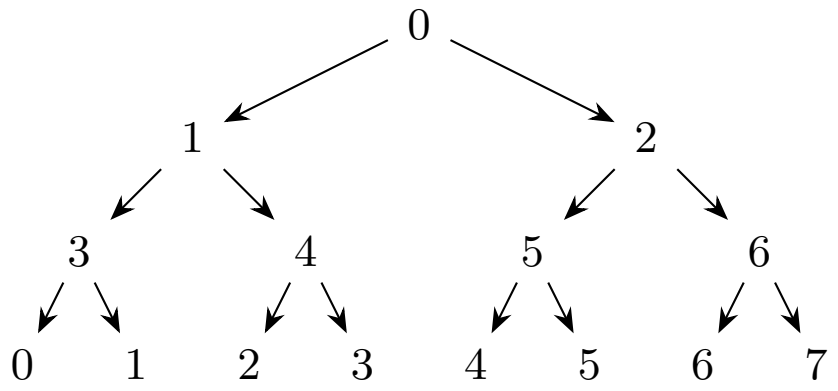
  \begin{subfigure}[t]{0.48\textwidth}
    \centering
    \begin{tikzpicture}[
      scale=0.5,
      level 1/.style={sibling distance=60mm},
      level 2/.style={sibling distance=30mm},
      level 3/.style={sibling distance=15mm},
      level distance=15mm,
      state/.style={minimum size=4mm, inner sep=0pt},
      edge from parent/.style={draw, ->, -Stealth}
      ]
      \node[state] (Root) {\footnotesize $0$}
      child { node[state] (L1-1) {\footnotesize $1$}
        child { node[state] (L2-1) {\footnotesize $3$}
          child { node[state] (L3-1) {\footnotesize $0$} }
          child { node[state] (L3-2) {\footnotesize $1$} }
        }
        child { node[state] (L2-2) {\footnotesize $4$}
          child { node[state] (L3-3) {\footnotesize $2$} }
          child { node[state] (L3-4) {\footnotesize $3$} }
        }
      }
      child { node[state] (L1-2) {\footnotesize $2$}
        child { node[state] (L2-3) {\footnotesize $5$}
          child { node[state] (L3-5) {\footnotesize $4$} }
          child { node[state] (L3-6) {\footnotesize $5$} }
        }
        child { node[state] (L2-4) {\footnotesize $6$}
          child { node[state] (L3-7) {\footnotesize $6$} }
          child { node[state] (L3-8) {\footnotesize $7$} }
        }
      };
    \end{tikzpicture}
    \caption{
      States and transitions of the tree-based protocol~\cite{YOYI2018} to solve the $8$-partitioning problem.
      This protocol has 15 states, all agents start in the upper-most node.
      The number inside each node is its output partition.
      This protocol can be generalized to any value of $k$ that is a power of two and requires $2k-1$ states.
    }
    \label{fig:tree-protocol}
  \end{subfigure}
  \caption{
    Graph representations of the states and transition functions of two protocols, the doubling protocol solving the $16$-threshold problem (left) and the tree-based protocol solving the $8$-partitioning problem (right).
    In those graphs, a node represents a state of the protocol and its label is the state's output.
    The transitions are depicted with the directed arcs: if a node $x$ has two out-going arcs to $y$ and $z$, it means that when two agents in state $x$ interact, one transitions into state $y$ and the other transitions into state $z$.
    This graphic representation is possible since the depicted protocols have the particularity that interactions between agents with different states leave the states unchanged.\protect\footnotemark
  }
  \label{fig:two-protocols}
\end{figure}

The model describes the agents as simple state machines each starting in a given initial state chosen by the problem instance.
Over time, a \emph{scheduler} selects pairs of agents for \emph{interaction}: the interacting agents learn each others state and update their states in response.
The goal is to define a \emph{transition function} that describes how two agents update their states upon interaction, together with an \emph{output value} assigned to each state, resulting in a \emph{protocol}. We then say that a protocol solves the considered problem if, for any initial states and any possible interaction schedule that the scheduler may craft, the population eventually presents a correct set of outputs forever.
Examples of well-studied problems include leader election~\cite{ER18,10.1145/3357713.3384312}, plurality consensus~\cite{AGV2015,AAG18,AAEGR2017,10.1145/3796701.3815913}, as well as the two problems of interest in this paper, $k$-\emph{threshold}~\cite{BEJ2018,CEL2023,C2024}, where the agents must decide whether the population size is greater or equal than $k$, and $k$-\emph{partitioning}~\cite{YOYI2018,YOI2020,DBLP:journals/paapp/MaoLLI26,DBLP:journals/ijnc/YasumiKOII19}, where each agent must output one of $k$ partitions so that the overall distribution is balanced; those last two problems are solved by the well-known protocols presented in \cref{fig:two-protocols}.

The study of population protocols focuses on two quantities of interest: the \emph{running time}, which is the number of interactions until stabilization (only well-defined against the random scheduler\footnote{The running time metric is only well-defined against the random scheduler which picks interactions uniformly at random, we then talk about the running time in expectation or with high probability.}),
and the \emph{state complexity} which is the number of states used by the protocol.
This paper studies solely the state complexity metric against the most powerful standard scheduler, the \emph{weakly fair scheduler}~\cite{AADFP2006}, which may craft any schedule as long as all pairs of agents interact infinitely often.
The other standard scheduler in the literature is the \emph{globally fair scheduler} which guarantees that any configuration that could be reached infinitely often via some specific interaction sequence will indeed be reached infinitely often~\cite{CEL2023} --- this is essentially an adversarial model for the random scheduler. 

\footnotetext{
  Note that this is not quite true for the doubling protocol as the state which outputs true broadcasts its state to the rest of the population to fit the problem's description.
  This broadcasting step is however a mere technicality and does not affect the number of states used.
}

A line of work already focuses on the design of protocols that use as few states as possible either against the weakly fair or globally fair schedulers, see for example the successive progress for plurality consensus~\cite{NR19,GHMSPS17,10.1145/3796701.3815913}, for the threshold problem~\cite{BEJ2018,K2022,C2024} or for the partitioning problem~\cite{YOYI2018,YOI2020,DBLP:journals/ijnc/YasumiKOII19,DBLP:journals/paapp/MaoLLI26}.
While most progress is made on the upper-bound front, deriving powerful lower-bounds for the most interesting problems remains out-of-reach for the most part.
Existing tight lower-bounds concern problems that can be solved with a constant number of states (where an exhaustive enumeration is possible, see~\cite{AGV2015} for the majority problem or~\cite{YOYI2018,YOI2020} for $2$-partitioning) or with additional assumptions like the self-stabilizing variant (see~\cite{CIW2012} for leader election) or the one-aware assumption for the threshold problem~\cite{BEJ2018}.
For more complicated problems in our setting, known lower-bounds are usually either trivial or not very informative as they do not go further than input and output considerations~(see \cite{NR19} for plurality consensus).
The only exception is the work of Czerner, Esparza and Leroux~\cite{CEL2023} who, for the first time, derived an assumption-free state lower-bound of $\Omega(\log \log k)$ for the $k$-threshold problem against the globally fair scheduler, which Czerner showed to be  asymptotically optimal~\cite{C2024} for infinitely many values of $k$.

\paragraph*{Our Contributions}

This paper presents the first general-purpose lower-bound technique for the state complexity of population protocols against the weakly fair scheduler.
Our technique relies on the construction of infinitely many different yet indistinguishable schedules, leading to a contradiction with the problem statement as we show that the considered protocol must fail on at least one of them.
We first introduce the notion of two-support, which is the set of non-unique states in a population, and show that, given an initial schedule, one can construct modified versions of that schedule that integrate more agents with states taken from the two-support.
The core of a proof using our technique lies in showing how to generate such additional states in a legal way, that is, starting from an initial configuration which complies with the problem's specifications.
To do this, we adapt multiple tools introduced in~\cite{CEL2023}, in particular, \emph{potential reachability} (a generalized framework where negative state counts are allowed) as well as the notion of a \emph{pumping argument} in populations protocols.

We first apply our technique to the $k$-threshold problem and show that any correct protocol must use $\Omega(\log k)$ states.
This implies that the elegant and well-known doubling protocol for $k$-threshold (see \cref{fig:doubling-protocol}, initial idea in~\cite{BEJ2018} and concretely presented in~\cite{DBLP:conf/csr/Kozachinskiy22})
is asymptotically state optimal.
As it is known that a protocol with $O(\log \log k)$ states can solve $k$-thresholds against the globally fair scheduler for infinitely many values of $k$ (from Czerner~\cite{C2024} in DISC 2024), our result on $k$-threshold provides the first separation in terms of state complexity between the two standard adversarial schedulers.

We then apply our technique to the $k$-partitioning problem to show a $2k-1$ lower-bound.
This is the first negative result that crosses the trivial $k+1$ result based on input and output considerations.
This new lower-bound on $k$-partitioning is exactly tight when $k$ is a power of two as it then matches the simple tree-based protocol (see \cref{fig:tree-protocol}, presented in~\cite{YOYI2018}).
Additionally, for $k=3$ we show how to strengthen our technique to prove the tighter lower-bound of $6>2k-1$ states. This shows, for the first time, that $k$-partitioning can be strictly harder when $k$ is not a power of two.

Many of the ideas in the analysis were developed through discussions with
ChatGPT Astra. See \cref{sec:usage-ai} for a detailed disclosure of
generative AI use, including links to the prompts that initiated these
discussions.

\paragraph*{Paper Outline}

In \cref{sec:technical-novely} we describe the main idea behind our lower-bound technique on a high-level. 
In \cref{sec:related-work} we discuss related work in further detail.
In \cref{sec:model}, we formally introduce the model, problems and some key notions.
\cref{sec:general-analysis} initializes the formal analysis by establishing various tools applicable to general population protocols that are applied in later sections to establish our lower-bounds for $k$-threshold and $k$-partitioning.
In \cref{sec:analysis-threshold} we formally state and prove the $\Omega(\log k)$ lower-bound for $k$-partitioning.
In \cref{sec:analysis-partitioning} we present our $2k-1$ state lower-bound for $k$-partitioning and the corresponding analysis.
In \cref{sec:analysis-partitioning-k3} we show a strengthened lower-bound for $3$-partitioning.
In \cref{sec:usage-ai} we describe our use of generative AI tools.
\cref{sec:conclusion} briefly concludes our paper.

\section{Technical Novelty}
\label{sec:technical-novely}

In this section, we give a high level overview of the new ideas that enabled our lower-bounds.
We introduce them chronologically along with the challenges met along the way.

\paragraph*{The Problem of Helper States}

We informally refer to ``helper states'' as states of a protocol which may appear at a certain point of the execution, fulfill some crucial role for the protocol's correctness, and then disappear.
Past simple input and output state requirements, tighter lower-bounds need to account for those helper states.
Our initial attempts to derive tight lower-bounds relied on the idea that any protocol with too few states must have states that ensure multiple roles at a time, i.e., that meaningfully interact with multiple other states.
Our technique would work as follows: we would insert well-chosen interactions inside a given original schedule to turn it into an incorrect execution.
The idea is that, since some states must ensure many roles at the same time, it should be unavoidable that two states that are not supposed to interact are anyway in the same configuration at the same time; we then make them interact.
We were however unable to prove more than a constant additive term with this type of technique.
The main reason is that the number of possible transitions grows like the square of the number of states: it quickly becomes hard to track what the protocol can do and what are its potential safeguard mechanisms.
In particular, we were never able to successfully exclude scenarios in which, although an interaction between two states would clearly be detrimental, either the two states somehow do not appear at the same time or, if we force them to exist at the same time, some chain reaction is triggered which later on fixes the damages.

In fact, finding tight lower-bounds becomes significantly simpler if one assumes additional restrictions on the helper states.
For instance for the $k$-threshold problem, if one assumes that there exists a particular state which can appear only if there are $k$ agents or more, it becomes possible to derive an exactly optimal, elegant proof that the considered protocol has at least $\log_2 k$ states --- a similar result was first derived by Blondin et al~\cite{BEJ2018} and later made exactly optimal and simpler by Kozachinskiy~\cite{K2022}, we added a copy of his result (\cref{thm:1-aware-lower-bound} in \cref{app:simple-state-lower-bounds}) for completeness.
A similar result is possible for the $k$-partitioning problem (\cref{thm:lb-partitioning-additional-assumptions} in \cref{app:simple-state-lower-bounds}): if one assumes that all the states of the protocol are present at the end of an execution, then $2k-1$ states are necessary.
As we could not make meaningful progress in this direction, we turned our attention to indistinguishability properties between schedulers.

\paragraph*{Indistinguishability and Two-Support}

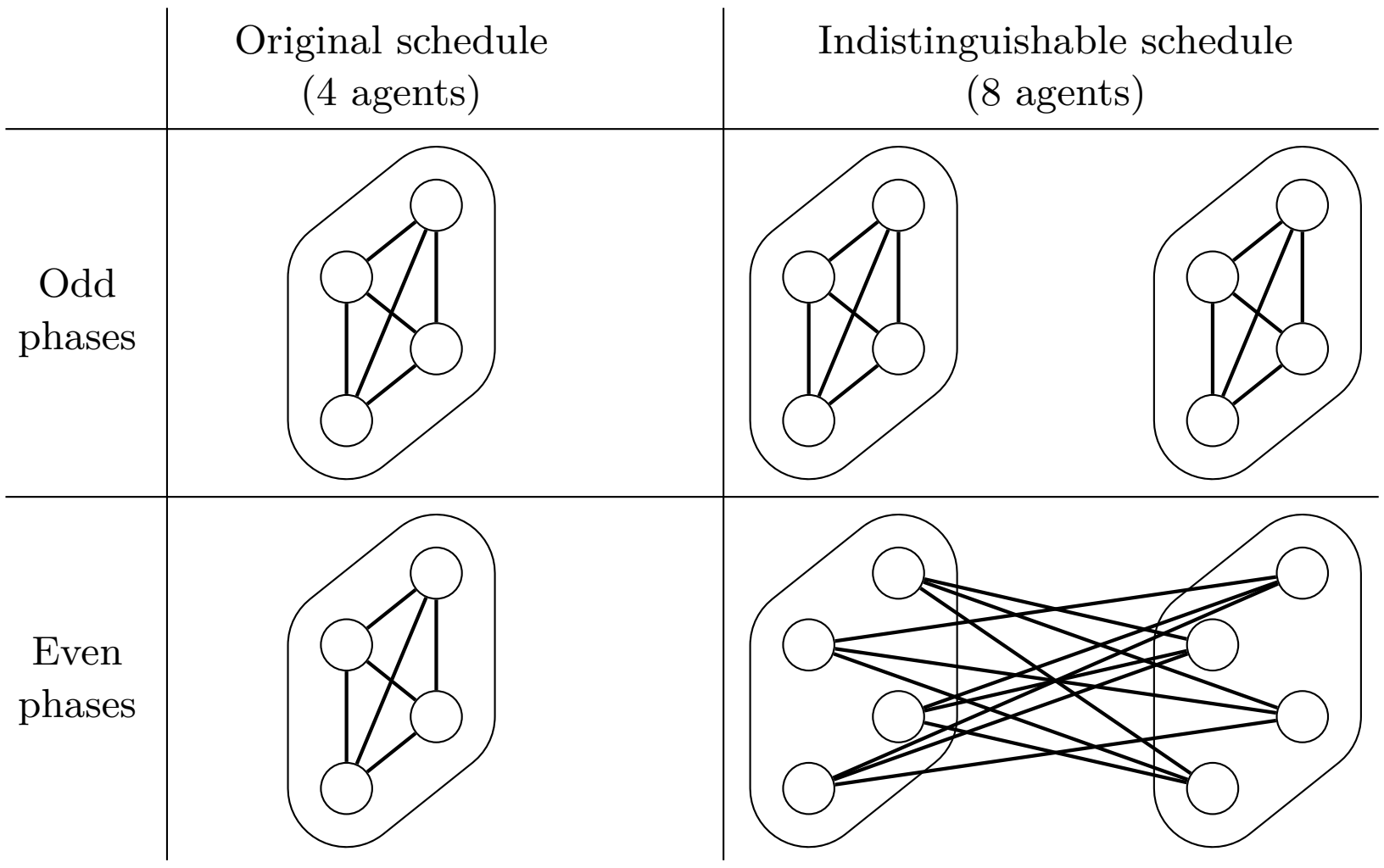
\begin{figure}[t]
  \centering
  \begin{tikzpicture}[
      agent/.style={circle, draw, fill=white, minimum size=4mm, inner sep=0pt, font=\footnotesize},
      interaction/.style={thick},
      face/.style={thin, dash pattern=on 2pt off 1.5pt},
      scale=0.7,
    ]
    \node[font=\small, align=center] at (0, 2.7) {Original schedule\\($4$ agents)};
    \node[font=\small, align=center] at (7.4, 2.7) {Indistinguishable schedule\\($8$ agents)};
    \draw (3.7, 3.4) -- (3.7, -6.1);
    \draw (-2.5, 3.4) -- (-2.5, -6.1);
    \draw (-4.3, -2.05) -- (11.0, -2.05);
    \draw (-4.3, 2.05) -- (11.0, 2.05);

    \foreach \ph/\y/\name in {1/0/Odd, 2/-4.1/Even} {
      \node[font=\small, align=center] at (-3.5, \y) {\name\\phases};

      \begin{scope}[shift={(-0.5,\y-1.2)}]
        \node[agent] (o\ph-1) at (0, 1.6) {};
        \node[agent] (o\ph-2) at (1, 2.4) {};
        \node[agent] (o\ph-3) at (1, 0.8) {};
        \node[agent] (o\ph-4) at (0, 0) {};
        \foreach \u/\v in {1/2, 1/3, 1/4, 2/3, 2/4, 3/4}
          \draw[interaction] (o\ph-\u) -- (o\ph-\v);
      \end{scope}

      \begin{scope}[shift={(4.65,\y-1.2)}]
        \foreach \s/\dx in {/0, '/4.5} {
          \node[agent] (d\ph-1\s) at (\dx, 1.6)   {};
          \node[agent] (d\ph-2\s) at (\dx+1, 2.4) {};
          \node[agent] (d\ph-3\s) at (\dx+1, 0.8) {};
          \node[agent] (d\ph-4\s) at (\dx, 0)   {};
        }
      \end{scope}
    }

    \begin{scope}[on background layer]
      \foreach \f/\s in {o1/, o2/, d1/, d1/', d2/, d2/'} {
        \draw[line width=9mm+0.8pt, line join=round]
          (\f-1\s.center) -- (\f-2\s.center) -- (\f-3\s.center) -- (\f-4\s.center) -- cycle;
        \draw[line width=9mm, line join=round, white, fill=white]
          (\f-1\s.center) -- (\f-2\s.center) -- (\f-3\s.center) -- (\f-4\s.center) -- cycle;
      }
    \end{scope}

    \foreach \u/\v in {1/2, 1/3, 1/4, 2/3, 2/4, 3/4} {
      \draw[interaction] (d1-\u) -- (d1-\v);
      \draw[interaction] (d1-\u') -- (d1-\v');
    }
    \foreach \u/\v in {1/2, 1/3, 1/4, 2/3, 2/4, 3/4} {
      \draw[interaction] (d2-\u) -- (d2-\v');
      \draw[interaction] (d2-\u') -- (d2-\v);
    }
  \end{tikzpicture}
  \caption{
    An original weakly fair schedule on four nodes in the left column, and the corresponding modified schedule on eight nodes in the right column.
    We partition the original schedule into infinitely many \emph{phases} that each contain all possible interactions.
    In this context, a node is an agent's ID and an edge is an interaction that happens during the considered phase.
    We construct the second schedule on a duplicated population that contains two agents $x$ and $x'$ for each agent $x$ in the original population, then whenever an interaction $(x, y)$ happens in the original schedule, (1) if the current phase is odd, perform interactions $(x, y)$ and $(x', y)$, or (2) if the current phase is even, perform interactions $(x, y')$ and $(x', y)$.
    That schedule is however not weakly fair as interactions $(x, x')$ never happen.
  }
  \label{fig:duplication-schedule}
\end{figure}

We then turned to indistinguishability properties to show lower-bounds.
The idea is as follows: given an original weakly fair schedule, construct another schedule on a different original population such that an indistinguishability relationship is upheld indefinitely between the two executions, contradicting the protocol's correctness in case the two executions should present different outputs.
We first tried a construction inspired by standard covering maps from distributed computing: given an original weakly fair schedule, duplicate the population (create agents $x$ and $x'$ for each original agent $x$) and then interleave (1) faithful replications of the original schedule in both population halves (first row of \cref{fig:duplication-schedule}) with (2) ``crossed'' interactions between the two population halves (second row of \cref{fig:duplication-schedule}).
This modified schedule maintains a strong indistinguishability between the two schedulers in the sense that any original agent $x$ always has the same state (and thus same output) as its copies $x$ and $x'$ in the modified schedule.
Clearly, this kind of statement is directly useful towards lower-bounds for the $k$-threshold problem as it is possible to start with an original population with fewer than $k$ agents (a ``no'' instance) and then augment it until the population size reaches $k$ while the output is unchanged, a contradiction.

This approach however does not work for our purpose as the modified schedule is not weakly fair: the interactions $(x, x')$ never happen.
Calling $n$ the size of the original population (before duplication), we miss $n$ interactions.
After some thoughts, one can realize that it is possible to insert back all those interactions while maintaining the indistinguishability if and only if no agent indefinitely holds a unique state in the original execution.
Indeed, if such an agent exists, it becomes a reliable manner for the protocol to tell the two executions apart: if no interaction with the same state happens then we are in the original population with $n$ agents, otherwise we are in the modified population with $2n$ agents.
Notice that both protocols in \cref{fig:two-protocols} have this property: for ``no'' instances of $k$-threshold, the doubling protocol stabilizes in a population where at least one of the states on the horizontal line is held by exactly one agent; the same happens for the tree-based protocol against instances of $k$-partitioning where the number of agents is not divisible by $k$, where at least one internal state (not a leaf in the depicted tree) is held by a unique agent in a stabilized configuration.
As unique states can reliably tell populations apart, we therefore focused on another schedule modification where we duplicate only the non-unique states of a configuration, we call it the \emph{two-support}.

\begin{figure}[!t]
  \centering
  \begin{tikzpicture}[
      agent/.style={circle, draw, fill=white, minimum size=5mm, inner sep=0pt, font=\footnotesize},
      idle/.style={draw=black!40, fill=white, text=black!40},
      straight/.style={},
      bendl/.style={bend left=14},
      bendr/.style={bend right=14},
      bendL/.style={bend left=28},
      interaction/.style={thick},
      scale=0.6,
    ]
    \def\statesof{{"q","r","r","s","s","r","r","s"}}
    \def\angof{{90,18,-54,-126,162,18,-54,-126}}
    \def\radof{{1.7,1.7,1.7,1.7,1.7,3.2,3.2,3.2}}

    \node[font=\small, align=center] at (0, 3.4) {Original schedule\\($5$ agents, $C_{\text{term}}$)};
    \node[font=\small, align=center] at (7.5, 3.4) {Indistinguishable schedule\\($8$ agents, $C_{\text{term}} + D$)};
    \draw (-3.4, 4.1) -- (-3.4, -16.6);
    \draw (3.4, 4.1) -- (3.4, -16.6);
    \foreach \x in {-4.45, 0, 7.4} \node at (\x, -15.85) {$\vdots$};
    \draw (-5.5, 2.65) -- (11.3, 2.65);
    \draw (-5.5, -3.3) -- (11.3, -3.3);
    \draw (-5.5, -9.3) -- (11.3, -9.3);

    \foreach \ph/\y/\act/\bu/\bv/\bdir in {0/0/{1,2,3,4,5}/0/0/straight,
        1/-6.0/{1,6,7,4,5}/0/0/straight, 2/-12.0/{1,2,7,5,8}/0/0/straight} {
      \node[font=\small, align=center] at (-4.45, \y) {Phase\\$P_{\ph}$};

      \begin{scope}[shift={(0, \y)}]
        \foreach \id in {1,...,5} {
          \pgfmathsetmacro{\ang}{\angof[\id-1]}
          \pgfmathsetmacro{\rad}{\radof[\id-1]}
          \pgfmathparse{\statesof[\id-1]}\edef\st{\pgfmathresult}
          \node[agent] (o\ph-\id) at (\ang:\rad) {$\st$};
        }
        \foreach \u/\v in {1/2, 1/3, 1/4, 1/5, 2/3, 2/4, 2/5, 3/4, 3/5, 4/5}
          \draw[interaction] (o\ph-\u) -- (o\ph-\v);
      \end{scope}

      \begin{scope}[shift={(7.4, \y)}]
        \foreach \id in {1,...,8} {
          \pgfmathsetmacro{\ang}{\angof[\id-1]}
          \pgfmathsetmacro{\rad}{\radof[\id-1]}
          \coordinate (d\ph-\id) at (\ang:\rad);
          \pgfmathparse{\statesof[\id-1]}\edef\st{\pgfmathresult}
          \def\isactive{0}
          \foreach \a in \act { \ifnum\a=\id\relax \global\def\isactive{1}\fi }
          \ifnum\isactive=0\relax
            \node[agent, idle] at (\ang:\rad) {$\st$};
          \fi
        }
        \foreach \u [count=\i] in \act {
          \foreach \v [count=\j] in \act {
            \ifnum\i<\j\relax
              \def\opts{straight}
              \ifnum\u=\bu\relax \ifnum\v=\bv\relax \edef\opts{\bdir}\fi\fi
              \draw[interaction, shorten <=2.5mm, shorten >=2.5mm] (d\ph-\u) to[\opts] (d\ph-\v);
            \fi
          }
        }
        \foreach \id in \act {
          \pgfmathsetmacro{\ang}{\angof[\id-1]}
          \pgfmathsetmacro{\rad}{\radof[\id-1]}
          \pgfmathparse{\statesof[\id-1]}\edef\st{\pgfmathresult}
          \node[agent] at (\ang:\rad) {$\st$};
        }
      \end{scope}
    }

    \begin{scope}[on background layer]
      \foreach \ph in {0, 1, 2} {
        \foreach \f in {o\ph, d\ph} {
          \draw[line width=8mm+0.8pt, line join=round]
            (\f-1.center) -- (\f-2.center) -- (\f-3.center) -- (\f-4.center) -- (\f-5.center) -- cycle;
          \draw[line width=8mm, line join=round, white, fill=white]
            (\f-1.center) -- (\f-2.center) -- (\f-3.center) -- (\f-4.center) -- (\f-5.center) -- cycle;
        }
      }
    \end{scope}
  \end{tikzpicture}
  \caption{
    Illustration of the schedule transformation of \cref{lem:terminal-preservence}.
    The original weakly fair schedule on five nodes is in the left column, and the modified schedule on eight nodes is in the right column.
    The configuration $C_{\text{term}}$ with state counts $C_{term}(q)=1, C_{term}(s)=2$ and $C_{term}(r)=2$ happens infinitely often in the original schedule.
    We partition the original schedule into infinitely many phases $P_0, P_1 \dots$ such that each phase (1) begins with $C_{\text{term}}$ and (2) contains all possible interactions.
    For each row, the considered phase is applied on the depicted $5$-cliques.
    In the right column, we augment the population with three more agents and assume they are in states $s$, $r$ and $r$ at the beginning of phase $P_{0}$ (Configuration $C_{\text{term}} + D$, here $D(s)=1$ and $D(r)=2$ with no other states being present in $D$).
    Since those three agents have states that are found twice in $C_{\text{term}}$ (i.e., part of $\tsupp{C_{\text{term}}}$, see \cref{def:support-and-two-support}), it is possible to include those agents in a new weakly fair schedule that is indistinguishable from the original schedule by performing successive rotations of the set of active agents (i.e., the agents part of the $5$-clique).
    Crucially, it remains to explain how to construct those additional agents with states in $D$ out of an initial configuration.
  }
  \label{fig:two-support-schedule}
\end{figure}
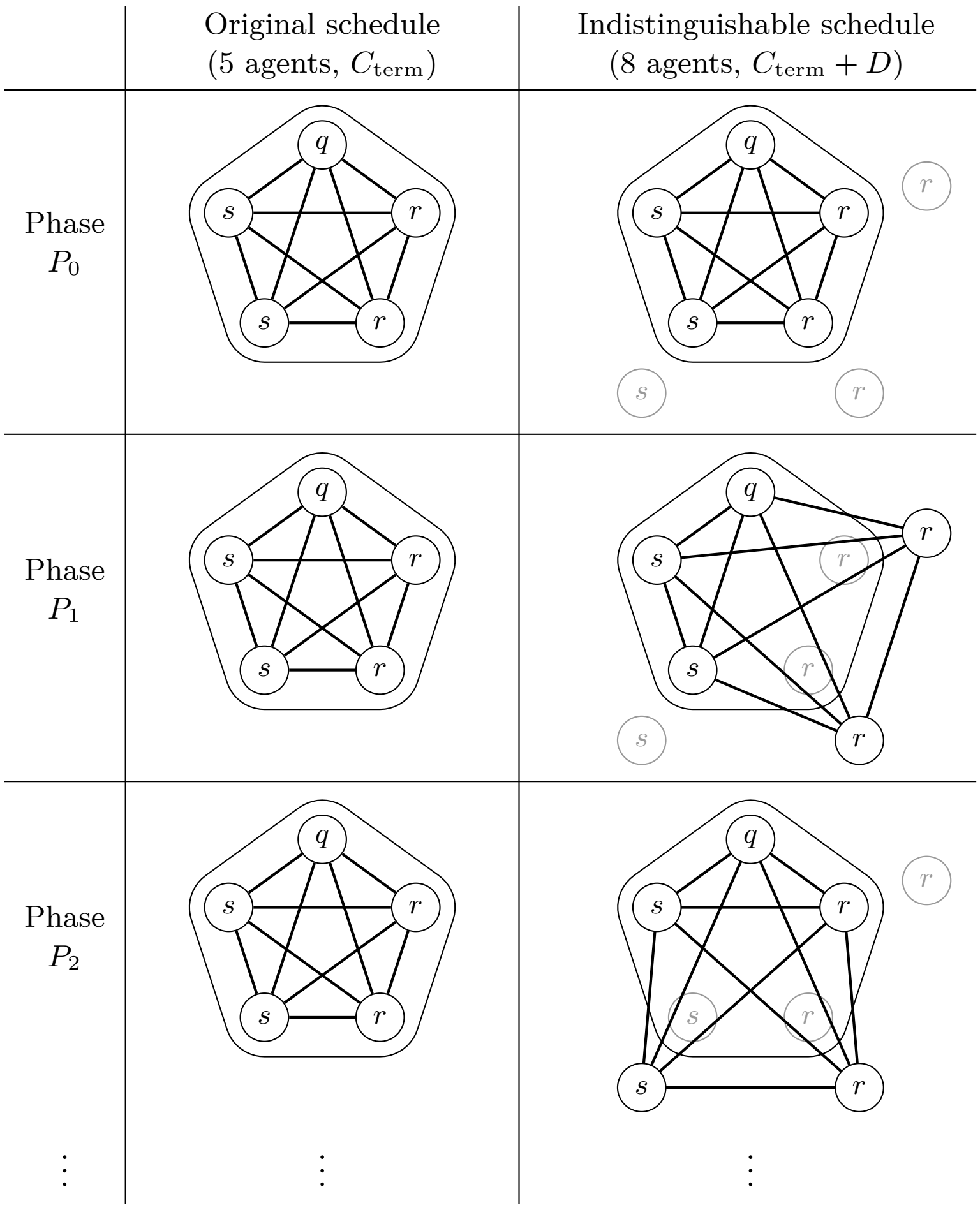

The lower-bound technique of this paper is based on the notion of two-support.
The two-support of a given configuration $C$, noted $\tsupp{C}$, is the set of states that are present two times or more in $C$.
As illustrated in~\cref{fig:two-support-schedule}, it is possible to modify an original weakly fair schedule by first isolating a configuration $C_{\text{term}}$ that happens infinitely often (a \emph{terminal configuration}, see \cref{def:terminal}) and then inserting agents whose states are in the two-support of $C_{\text{term}}$: at all times we maintain a sub-population of \emph{active agent} in the augmented population (the $5$-cliques in~\ref{fig:two-support-schedule}) with the same configuration as in the original population, and for each interaction in the original schedule we trigger the same interaction (state-wise) in the active agents.
We keep doing this until two conditions are met: (1) all interactions happened in the original population (and thus also in the sub-population of active agents) and (2) the original population is back in configuration $C_{\text{term}}$; when this happens, we say that we reached the end of the current \emph{phase}, we then change the active set to include agents that did not interact (change from one row to the next in~\cref{fig:two-support-schedule}) and start the next phase.
\cref{lem:terminal-preservence} states that it is possible to change the active sub-population in a cyclic manner to include all possible interactions, repeating this cycle in a loop thus gives a weakly fair schedule.
Unlike the previous approach in~\cref{fig:duplication-schedule}, it remains to explain how to create additional agents whose states are precisely in the two-support of a given population.

\paragraph*{Potential Reachability and Buffers of Agents}

In 2023, Czerner, Esparza and Leroux~\cite{CEL2023} introduced the notion of \emph{potential reachability} (see \cref{def:weak-reachability}) in population protocol inspired by known techniques in vector addition systems.
Potential reachability is a weaker form of execution that allows to trigger a transition between two states in a population \textbf{even if no agent currently has the involved states}: a transition $(q, r) \to (s, t)$ simply amounts to decrement by $1$ the number of agents in states $q$ and $r$ and increment by $1$ the number of agents in $s$ and $t$; if no agents has state $q$ or $r$ then their quantity becomes a negative value.
They however enforce that the final configuration has non-negative counts for all states.
While clearly illegal in our setting, potential reachability enables to build actual lower-bounds for two reasons.
First, working under the weaker potential reachability restrictions significantly simplifies the search for worst-case schedules as we can now see configurations and transitions as mere vectors while an execution becomes a simple vector addition; in particular, a decisive property is that the order of the transitions is no longer relevant.
Second, it is possible to turn a potentially reachable execution into a legal one by combining it with a \emph{large-enough buffer of agents} whose role is to provide the missing agents when needed (see \cref{cor:reach-conversion}).

\paragraph*{Our Lower Bound Technique}

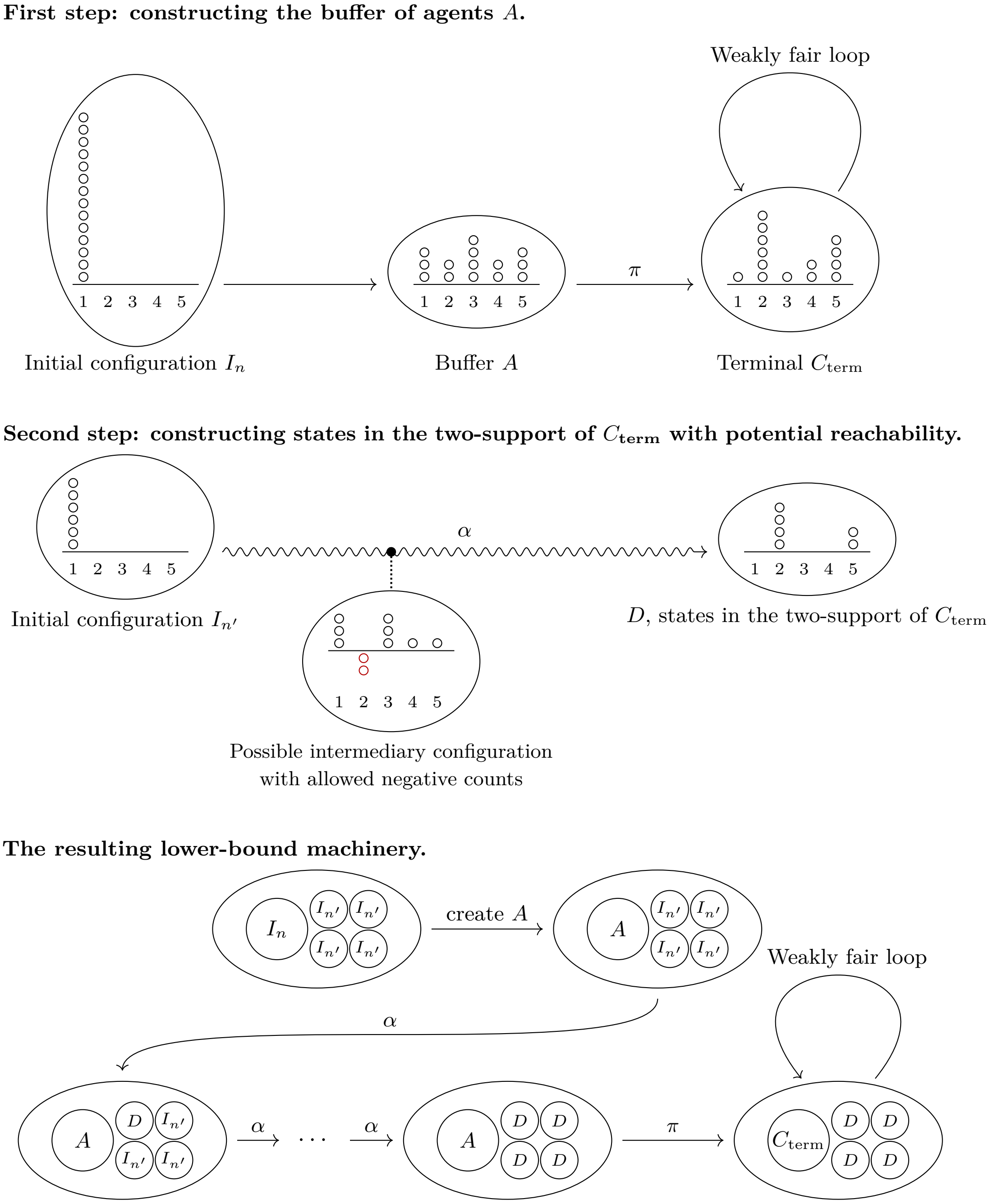
\begin{figure}[!tp]
  \centering
  \def\histocapy{}
  \newcommand{\histo}[5]{%
    \begin{scope}[shift={#1}]
      \draw (0.1,0) -- (1.95,0);
      \foreach \c [count=\i] in {#2} {
        \node[font=\scriptsize] at (\i*0.36-0.1, #3) {$\i$};
        \ifnum\c>0
          \foreach \k in {1,...,\c} \node[ag] at (\i*0.36-0.1, -0.07+\k*0.18) {};
        \fi
        \ifnum\c<0
          \pgfmathtruncatemacro{\m}{-\c}
          \foreach \k in {1,...,\m} \node[ag, neg] at (\i*0.36-0.1, 0.07-\k*0.18) {};
        \fi
      }
      \gdef\hmax{0}\gdef\hmin{0}
      \foreach \c in {#2} {
        \pgfmathsetmacro{\tmp}{max(\hmax,\c)}\xdef\hmax{\tmp}
        \pgfmathsetmacro{\tmp}{min(\hmin,\c)}\xdef\hmin{\tmp}
      }
      \pgfmathsetmacro{\ytop}{\hmax*0.18+0.04}
      \pgfmathsetmacro{\ybot}{min(#3-0.14, \hmin*0.18-0.04)}
      \pgfmathsetmacro{\cy}{(\ytop+\ybot)/2}
      \pgfmathsetmacro{\ea}{1.3}
      \pgfmathsetmacro{\eb}{((\ytop-\ybot)/2+0.06)*1.3}
      \pgfmathsetmacro{\ex}{\ea*sqrt(1-(\cy/\eb)^2)}
      \draw[histo ellipse] (1.025, \cy) ellipse ({\ea} and {\eb});
      \coordinate (#4-top) at (1.025, \cy+\eb);
      \coordinate (#4-w) at (1.025-\ex, 0);
      \coordinate (#4-e) at (1.025+\ex, 0);
      \coordinate (#4-r1) at ({1.025+\ea*cos(18)}, {\cy+\eb*sin(18)});
      \coordinate (#4-r2) at ({1.025+\ea*cos(-18)}, {\cy+\eb*sin(-18)});
      \coordinate (#4-t1) at ({1.025+\ea*cos(60)}, {\cy+\eb*sin(60)});
      \coordinate (#4-t2) at ({1.025+\ea*cos(120)}, {\cy+\eb*sin(120)});
      \ifx\histocapy\empty
        \node[font=\small, align=center, anchor=north] at (1.025, \cy-\eb-0.05) {#5};
      \else
        \node[font=\small, align=center, anchor=base] at (1.025, \histocapy) {#5};
      \fi
    \end{scope}}
  \tikzset{
    ag/.style={circle, draw, minimum size=1.3mm, inner sep=0pt},
    neg/.style={draw=red!70!black},
    histo ellipse/.style={},
    pr/.style={-{Computer Modern Rightarrow}, decorate, decoration={snake, amplitude=0.6mm, segment length=2mm, post length=1.5mm}},
  }
  {\raggedright\small\textbf{First step: constructing the buffer of agents $A$.}\par}\smallskip
    \begin{tikzpicture}
      \def\histocapy{-1.25}
      \histo{(0,0)}{14,0,0,0,0}{-0.25}{I}{Initial configuration $I_n$}
      \histo{(5,0)}{3,2,4,2,3}{-0.25}{A}{Buffer $A$}
      \histo{(9.6,0)}{1,6,1,2,4}{-0.25}{C}{Terminal $C_{\text{term}}$}
      \draw[-{Computer Modern Rightarrow}] ([xshift=2mm]I-e) -- ([xshift=-2mm]A-w);
      \draw[-{Computer Modern Rightarrow}] ([xshift=2mm]A-e) -- node[above, font=\small] {$\pi$} ([xshift=-2mm]C-w);
      \draw[-{Computer Modern Rightarrow}, shorten >=1mm, shorten <=1mm] (C-t1) .. controls +(1.6,2.4) and +(-1.6,2.4) .. node[above, font=\small] {Weakly fair loop} (C-t2);
    \end{tikzpicture}

  \vspace{1.3em}
  {\raggedright\small\textbf{Second step: constructing states in the two-support of $C_{\text{term}}$ with potential reachability.}\par}\smallskip
    \begin{tikzpicture}
      \histo{(0,0)}{6,0,0,0,0}{-0.25}{I}{Initial configuration $I_{n'}$}
      \begin{scope}[histo ellipse]
        \histo{(3.9,-1.45)}{3,-2,3,1,1}{-0.75}{M}{\footnotesize Possible intermediary configuration\\\footnotesize with allowed negative counts}
      \end{scope}
      \histo{(10,0)}{0,4,0,0,2}{-0.25}{D}{$D$, states in the two-support of $C_{\text{term}}$}
      \draw[pr] ([xshift=2mm]I-e) -- node[above=1mm, font=\small] {$\alpha$} ([xshift=-2mm]D-w);
      \coordinate (amid) at (M-top |- I-e);
      \fill (amid) circle (0.7mm);
      \draw[densely dotted, thick] (amid) -- (M-top);
    \end{tikzpicture}

  \vspace{1.3em}
  {\raggedright\small\textbf{The resulting lower-bound machinery.}\par}\smallskip
    \begin{tikzpicture}[
        conf/.style={circle, draw, minimum size=9mm, inner sep=0pt, font=\small},
        sconf/.style={circle, draw, minimum size=5.5mm, inner sep=0pt, font=\scriptsize},
        >={Computer Modern Rightarrow},
      ]
      \newcommand{\pconf}[4]{%
        \begin{scope}[shift={#1}]
          \node[conf] (#2-big) at (0,0) {#3};
          \foreach \l [count=\j from 0] in {#4} {
            \pgfmathsetmacro{\px}{0.76+mod(\j,2)*0.58}
            \pgfmathsetmacro{\py}{0.29-floor(\j/2)*0.58}
            \node[sconf] (#2-s\j) at (\px,\py) {\l};
          }
          \node[draw, ellipse, inner sep=0.4mm, fit=(#2-big) (#2-s0) (#2-s3)] (#2) {};
        \end{scope}}
      \pconf{(2.5,0)}{c1}{$I_n$}{$I_{n'}$,$I_{n'}$,$I_{n'}$,$I_{n'}$}
      \pconf{(7.5,0)}{c2}{$A$}{$I_{n'}$,$I_{n'}$,$I_{n'}$,$I_{n'}$}
      \draw[->, shorten >=1.5mm, shorten <=1.5mm] (c1) -- node[above, font=\small] {create $A$} (c2);

      \pconf{(-0.35,-3.1)}{c3}{$A$}{$D$,$I_{n'}$,$I_{n'}$,$I_{n'}$}
      \node[font=\large] (dots) at (3.05,-3.1) {$\cdots$};
      \pconf{(5.3,-3.1)}{c4}{$A$}{$D$,$D$,$D$,$D$}
      \pconf{(10.15,-3.1)}{c5}{$C_{\text{term}}$}{$D$,$D$,$D$,$D$}
      \draw[->, shorten >=1.5mm, shorten <=1.5mm] (c2.south) .. controls +(0,-1.2) and +(0,1.2) .. node[pos=0.5, above, font=\small] {$\alpha$} (c3.north);
      \draw[->, shorten >=1.5mm, shorten <=1.5mm] (c3) -- node[above, font=\small] {$\alpha$} (dots);
      \draw[->, shorten >=1.5mm, shorten <=1.5mm] (dots) -- node[above, font=\small] {$\alpha$} (c4);
      \draw[->, shorten >=1.5mm, shorten <=1.5mm] (c4) -- node[above, font=\footnotesize] {$\pi$} (c5);
      \begin{pgfinterruptboundingbox}
      \draw[->, shorten >=1mm, shorten <=1mm] (c5.60) .. controls +(1.7,2.1) and +(-1.7,2.1) .. node[above, xshift=1.3mm, font=\small] {Weakly fair loop} (c5.120);
      \end{pgfinterruptboundingbox}
    \end{tikzpicture}

  \vspace{0.8em}
  \caption{
    Overview of our lower-bound technique on a protocol with states $\{1, \dots, 5\}$.
    Each histogram shows how many agents are in each state; red agents below the axis are negative counts, which potential reachability (\cref{def:weak-reachability}) allows in the intermediate configurations of $\alpha$ (dashed, hanging from the arrow of $\alpha$).
    Bottom: the population has $n + 4n'$ agents throughout (here $\lambda = 4$).
    The buffer $A$ is created from $n$ agents, then the potentially reachable execution $\alpha$, made legal with $A$, is applied $\lambda$ times, each time turning $n'$ agents in initial states into $D$ (the pumping argument of~\cref{lem:pumping-v2}).
    Finally, $A$ is turned into $C_{\text{term}}$ and a weakly fair schedule (\cref{lem:output-stable}) is run on $C_{\text{term}} + \lambda D$.
  }
  \label{fig:technique}
\end{figure}

We can now describe our lower-bound technique, also illustrated in \cref{fig:technique}.
It proceeds in two steps.
\begin{itemize}
\item
  First, construct a configuration $A$ called a \textbf{buffer of agents} with the property that it contains all possible states.
  Note that it is always possible to construct such a configuration (create each state in isolation as, without loss of generality, each state can be reached), one may need to create it with caution so it respects certain properties needed later, for instance that each state should be present in a certain quantity or the number of agents should be lower than a certain value (that last property is needed for our bound on $k$-threshold as we want it to be a no instance).
Once the buffer $A$ is constructed, run a weakly fair scheduler on $A$ and call $C_{\text{term}}$ a configuration that happens infinitely often during that execution, i.e., it is a terminal configuration (\cref{def:terminal}).
\item
  Second, \textbf{under the relaxed potential reachability rules}, construct a configuration $D$ that only contains states that are in the two-support of the previously-constructed configuration $C_{\text{term}}$.
  We present a general-purpose decomposition technique (see \cref{lem:decomp}) to achieve this based on the celebrated Steinitz Lemma (see \cref{lem:steinitz}): considering an execution leading to $C_{\text{term}}$, we recursively partition the transitions (i.e., vectors) and show that, under certain conditions, there exists a non-empty subset of transitions whose sum is a configuration with non-negative values (thus qualifying for potential reachability) where only the states in the two-support of $C_{\text{term}}$ are strictly positive.
\end{itemize}

Once we constructed the buffer of agents $A$ and the potentially reachable execution to obtain $D$, our technique enables to construct infinitely many weakly fair schedules that each lead to different terminal configurations (i.e. with a different number of agents or different state concentrations) while all executions are indistinguishable from the agent's points of view in the sense that each consists of the exact same state transitions in the same order.

Given the previous two steps, here is how to construct those schedules, see also the last part of~\cref{fig:technique}.
Start by constructing the buffer $A$, then add some more agents (in an initial state) and run on them the previously-constructed potentially reachable execution while using $A$ to make it a legal execution.
At this point, something interesting happens: after the potentially reachable execution finished, we are left with a configuration that contains $A$ (see \cref{lem:pumping-v2}); in other words, using the buffer $A$ to make potentially reachable executions legal does not affect $A$.
This is a consequence of our requirement that potentially reachable executions gives a final configuration with non-negative state quantities, which implies that any agent that was given to fill in missing states is eventually given back during the execution's natural course.
We can therefore repeat the process in a pumping argument fashion (see~\cref{lem:pumping-v2}, also used in~\cite{CEL2023}): as many times as desired, we can add another batch of agents in an initial state and run the potentially reachable execution made legal using $A$.
We thus obtain infinitely many execution prefixes.
Finally, after running some number $\lambda$ of potentially reachable executions, we close the pumping argument by turning $A$ into the terminal configuration $C_{\text{term}}$.
We are left with configuration $C_{\text{term}} + \lambda D$ where $C_{\text{term}}$ is terminal and $\lambda D$ only consists of states in the two-support of $C_{\text{term}}$, allowing us to run a weakly fair schedule which is indistinguishable from one that is run only on $C_{\text{term}}$ as previously described.

\section{Related Work}
\label{sec:related-work}
\label{sec:relation-to-czerner}

In this section, we discuss more in depth the current literature on state complexity in population protocols.

\paragraph*{Tight Bounds for Protocols with Constant State Complexity}
Tight bounds are known for problems solved by protocols with a constant number of states as, in the worst case, an exhaustive enumeration of all possible protocols is possible to find the optimum.
The simplest example of such a problem is the standard leader election problem where exactly one agent must eventually have a leader output while all the other have a follower output.
This problem can be solved against all standard schedulers with a simple protocol with two states: every agent starts as a leader and, when two leaders interact, one stays a leader while the other becomes a follower; this protocol is trivially optimal because the problem statement specifies two output values.
The well-studied \emph{majority} problem also admits a solution with constant state complexity.
This problem assigns each agent one of two possible opinions (or \emph{colors}) and each agent must eventually output the color with the largest initial support.
It can be solved with only four states (the protocol was concurrently found in \cite{doi:10.1137/110823018} and \cite{MNRS17}), which is provably the best possible in terms of state complexity~\cite{AGV2015} against a weakly fair scheduler: the reasoning goes by contradiction on a three-states protocols with a simple case distinction on the state transition function.
Similarly, one can show that the $2$-partitioning~\cite{YOYI2018,YOI2020} admits a protocol with only three states, which is optimal.

\paragraph*{Tight Bounds with Additional Restrictions}

The community explored restrictions of the population protocol framework that allow to derive state-optimal protocols in a simpler manner, for instance, \emph{self-stabilizing} variants.
In the self-stabilizing variant, we require that the population stabilizes to a desired configuration for all initial configurations.
This setting makes the search for lower bounds significantly simpler as it allows to spot a protocol's vital recovery mechanism and then freely craft a worst-case starting configuration which undermines that mechanism.
However, the self-stabilizing assumption may drastically increase the number of required states and potentially make it dependent on the population size: while the leader election problem can be solved with two states in the normal setting, it requires $n$ states in the self-stabilizing setting~\cite{CIW2012}.

Another notable restriction specifically concerns the $k$-threshold problem (where each agent must decide whether the population size is greater or equal than $k$).
Blondin et al~\cite{BEJ2018} isolated a property called \emph{one-awareness} which enforces that the considered protocol admits a particular state which can appear in a configuration if and only if the population size is $k$ or greater.
Under this restriction, the authors proved that no protocol can solve $k$-partitioning with fewer than $O(\log k)$ states, this bound was later improved to $\log_2 k$ by Kozachinskiy~\cite{K2022}, which matches the state complexity of the doubling protocol (see \cref{fig:doubling-protocol}).
The one-aware restriction is quite natural as it encompasses the protocols that ``count'' the number of agents --- an agent which counted $k$ agents so far knows for sure that there are more than $k$ agents in the population and therefore qualifies for the definition of one-aware.
It is known that a non one-aware protocols exists~\cite{C2024} that works against the globally fair scheduler.
Furthermore, we managed to construct a protocol that solves $k$-threshold under a weakly fair scheduler and is not one-aware. However, this protocols is artificial, requires $\Theta(k)$ states and is  therefore not asymptotically state-optimal.
As noticed by Kozachinskiy~\cite{K2022}, the one-aware hypothesis is tailored for the $k$-threshold problem and has no direct equivalent for other problems.

\paragraph*{State-Of-The-Art in the General Case}

As of today, our comprehension of state complexity for general problems in the standard setting is quite limited as we lack general lower bound techniques.
For instance, one of the most notable series of results in population protocols concerns the generalization of the majority problem to multiple colors, called \emph{plurality consensus}, where each agent starts with an initial \emph{color} between $0$ and $k-1$ and it must eventually output the color with highest initial support in the population.
The first work to specifically optimize for state complexity was done by G\k{a}sieniec et al.~\cite{GHMSPS17} who derived a protocol with $O(k^7)$ states against a weakly fair scheduler which was later improved to $k^3$~\cite{10.1145/3796701.3815913}.
The only known lower bound is $\Omega(k^2)$~\cite{NR19}: intuitively, the authors show that, in addition to their outputs, all agents must also keep their initial input in memory at all time since a subset of agents may be revealed later on and force to recompute from scratch.
While not trivial, this result relies solely on input and output considerations and thus does not capture the internal logic needed to solve the problem.

To our knowledge, so far only one result could capture the number of states required beyond input and output considerations: the work from Czerner, Esparza, and Leroux~\cite{CEL2023}.
They developed an $\Omega(\log \log k)$ state lower-bound for the $k$-threshold problem against the globally fair scheduler.
Our analysis shares various ingredients with this work: potential reachability, converting reachability via a buffer of agents, decomposing potential reachability relationships, and a pumping lemma.
Our contribution consists of adapting and refining this framework for weakly fair executions and extending its applications to the $k$-partitioning problem.
Whereas~\cite{CEL2023} relies on sets of basis configurations, we work directly with weakly fair executions through the notions of terminal configurations and two-support.
We also sharpen the decomposition technique, shrinking the subsets from $2^{O(s\log s)}$ to $2^{O(s)}$ agents, where $s=|Q|$ is the number of states.
Together, these refinements yield our asymptotically tight $\Omega(\log k)$ state lower-bound for $k$-threshold against a weakly fair scheduler.

\paragraph*{Complementary Works on Time-Space Trade-Offs}

A complementary line of work studies time-space trade-offs under the uniformly random scheduler which chooses each new interaction uniformly at random.
In this framework, the stabilization time corresponds to the expected number of interactions needed to stabilize to a correct configuration. Many results are expressed with the expected \emph{parallel time}, which is the expected stabilization time divided by $n$, the size of the population.
Most of the literature focuses on the majority and leader election problems, a seminal work from Alistarh et al.~\cite{AAEGR2017} shows that achieving polylogarithmic expected parallel stabilization time requires $\Omega(\log\log n)$ states for both problems in the worst case.
For exact majority, Alistarh, Aspnes, and Gelashvili~\cite{AAG18} strengthen this bound to $\Omega(\log n)$ states for protocols stabilizing in $O(n^{1-c})$ expected parallel time for any $c>0$.

\section{Model and Concepts}
\label{sec:model}

In this section, we first recall the standard model of population protocols expressed with vector notations as in~\cite{CEL2023}: configurations and transitions are seen as one-dimensional vectors.
This is a slight change compared to usual notations (in particular the seminal paper from Angluin et al.~\cite{AADFP2006}) but will simplify mathematical expressions to a great extent.
We then introduce the main concepts used in our lower-bound technique -- terminal configuration, two-support, potential reachability -- and the problems addressed in this paper, $k$-threshold and $k$-partitioning.

\subsection{Basic Definitions}

\paragraph*{Notations}

For a $d$-dimensional vector $v$, we denote by $v(i)$ the $i$-th coordinate for $1 \leq i \leq d$. We use $\norm{v} = \sum_{i=1}^{d} |v(i)|$ to denote the $\ell_1$-norm.  We denote by $\vsum{v}$ the coordinate-wise sum, i.e., $\vsum{v} = \sum_{i=1}^{d} v(i)$. By $\unit{i}$ we denote the $i$-th base unit vector that has $\unit{i}(i)=1$ and $\unit{i}(j)=0$ for $j \neq i$. Therefore $\sum_{i=1}^{d} \unit{i}$ denotes the vector of ones.  By $\zero$, we denote the $0$ vector. By $\one$ we denote the one vector $\sum_{i=1}^{d} \unit{i}$. We write $v \succeq w$ to denote that $v(i) \geq w(i)$ for all $1 \leq i \leq d$. By $[i]$ we denote the set $\{1,2,3,...,i\}$ for $i \geq 1$. $\N$ denotes the natural numbers, including $0$.

\paragraph*{IDs, Schedule, Scheduler}

Calling $n$ the size of the consider population, we refer to each agent in the population with IDs which are integer numbers in $[n]$ so that each agent has a unique ID --- we later define an agent as a pair (ID, state).

\begin{definition}[Interaction, Schedule, Scheduler]
  \label{def:scheduler}
  Let $n$ be the considered population size.
  An \emph{interaction} is a pair of two different IDs in $[n]$.
  A \emph{schedule} is an infinite sequence of interactions.
  A \emph{scheduler} is a set of schedules.
\end{definition}

We can now define the scheduler of interest in this paper, the \emph{weakly fair scheduler}:
\begin{definition}[Weakly Fair Scheduler]
  \label{def:weakly-fair-scheduler}
  The weakly fair scheduler is the scheduler which contains all schedules where all possible interactions happen infinitely often on any population size.
\end{definition}

\paragraph*{State Space, Configuration, Transition}

\begin{definition}[State, State Space]
  A state $q$ is a number in $\mathbb{N} \setminus \{0\}$.
  A state space $Q$ is a non-empty set of states.
  Calling $s = |Q|$, we always assume that the states in $Q$ are all natural numbers between $1$ and $s$.
\end{definition}

\begin{definition}[Configuration]
  Let $Q$ be a state space with size $s$.
  A configuration $C$ under $Q$ is a vector in $\mathbb{N}^{s}$.
\end{definition}

\begin{definition}[Transition]
  Let $Q$ be a state space.
  A transition under $Q$ is a vector $t = \unit{p'} + \unit{q'} - \unit{p} - \unit{q}$ where $p$, $q$, $p'$ and $q'$ are states of $Q$.
\end{definition}

\paragraph*{Agent, Protocol, Execution}

\begin{definition}[Agent]
  \label{def:agent}
  Let $Q$ be a state space.
  An agent is a pair $(i, q)$ where $i$ is an ID and $q \in Q$ is a state, we then say that the agent has state $q$.
\end{definition}

\begin{definition}[Population]
  \label{def:population}
  Let $Q$ be state space.
  A population of size $n$ under $Q$ is a set of $n$ agents such that each agent has a unique ID in $[n]$ and has a state in $Q$.
\end{definition}

Note that, given a population, we can naturally obtain the corresponding configuration by ``stripping out'' the IDs.

\begin{definition}[Protocol]
  Assume given a set of inputs $X$ and a set of outputs $Y$ which model the possible inputs and outputs of the considered problem.
  A protocol for that problem defines
  \begin{enumerate}
  \item
    A state space $Q$
  \item
    An input function $in : X \to Q$
  \item
    An output function $out : Q \to Y$
  \item
    A transition function $\delta : Q \times Q \to Q \times Q$
  \end{enumerate}
\end{definition}

Let $p$ and $q$ be two states, and let $(p', q') = \delta(p, q)$ as defined in the considered protocol.
The corresponding transition is $t = \unit{p'} + \unit{q'} - \unit{p} - \unit{q}$, applying this transition to a configuration $C$ then yields the new configuration $C + t$; this assumes that $C$ has the necessary states to do so, i.e., that $C \succeq \unit{p} + \unit{q}$.
We explicitly define below the sequence of configurations obtained by running a schedule, called an execution.

\begin{definition}[Execution]
  \label{def:execution}
  We are given a population size $n$, a schedule $\pi$ on $n$, a protocol $P = (Q, in, out, \delta)$ with input set $X$, and finally an initial assignement $\iota$ from $[n]$ to $X$.
  An execution is the infinite sequence of configurations obtained by running the schedule on the initial population, we now describe how the population evolves with time.
  The first population is the set of agents $(i, in(\iota(i)))$ for all $i \in [n]$.
  Given a previous population, we construct the next one as follows: let $(i, j)$ be the incoming interaction of $\pi$ and let $p$ and $q$ be the states of the agents with IDs $i$ and $j$; calling $(p', q') = \delta(p, q)$, then the next population is obtained by replacing agents $(i, p)$ and $(j, q)$ with $(i, p')$ and $(j, q')$.
\end{definition}

\paragraph*{Reachability, Output-Stabilization, Solving a Problem}

\begin{definition}[Reachability]
We say that a configuration $C \in \N^s$ reaches configuration $D \in \N^s$ via a sequence of transitions $\alpha= t_1,t_2,...,t_{|\alpha|}$ if
\[
    C \transit{t_1}C_1 \transit{t_{2}} C_2 ... \transit{t_{|\alpha|}} D
\]
We abbreviate this notion by writing $C \transit{\alpha}D$. By writing $C \transit{*} D$, we say that there exists some finite multiset of transitions $\beta \subseteq \mathcal{T}$ such that $C \transit{\beta}D$. If $\alpha = \{t\}$ consists of a single transition, we may write $C \transit{t}D$. If $\alpha= \emptyset$, then $C$ is only reached by itself, i.e., $C \transit{\emptyset} C$
\end{definition}

\begin{definition}[Output-Stable]
  \label{def:output-stable}
  Considering a protocol with output function $out : Q \to Y$, we call a configuration $C$ output-stable, if it holds for all $D$ with $C \transit{*}D$ and all $y \in Y$ that 
    \[
        \sum_{\substack{q \in [s] \\ \out{q}=y}} C(q) =  \sum_{\substack{q \in [s] \\ \out{q}=y}} D(q).
    \]
    In other words, the multiset of outputs does not change.
\end{definition}

\begin{definition}[Problem, Correct Execution, Solving a Problem]
  \label{def:problem}
  A \emph{problem} is defined by an input set $X$, an output set $Y$, and a mapping between multisets of inputs and multisets of outputs.
  Let $I$ be the multiset of inputs assigned to the agents at the start of an execution, we say that this execution is \emph{correct} if (1) the execution contains an output-stable configuration, and (2) that output-stable configuration is in the image of $I$ under the problem's mapping.
  Finally, we say that a protocol \emph{solves a problem} against a given scheduler if all possible executions (i.e., for all schedules and all input assignments) solve the problem.
\end{definition}

\subsection{Key Concepts and Addressed Problems}

\paragraph*{Potential Reachability, Two-Support,}

\begin{definition}[Potential Reachability~\cite{CEL2023}]
\label{def:weak-reachability}
We say a configuration $C \in \N^s$ potentially reaches a  configuration $D \in \N^s$ via a multiset of transitions $\alpha=\{t_1,t_2,...,t_{|\alpha|}\}$, if $D = C + \sum_{t \in \alpha} t$
We abbreviate this by $C {\wtransit{\alpha}}D$. If $\alpha = \{t\}$, we may write $C \wtransit{t} D$. 
\end{definition}

Intuitively, this expresses that the successive applications of $t_1,t_2, ..., t_{|\alpha|}$ may not be admissible in a proper population protocol. However, the final result $D$ is non-negative and appears as a proper configuration.
Note that  $C \transit{\alpha} D$ always implies 
$C \wtransit{\alpha} D$, where we slightly abuse notation and implicitly convert the sequence of transitions $\alpha$ into a corresponding multiset. 
Conversely, when performing this conversion into the other direction, we identify a multiset of transitions with a sequence containing all the vectors in an arbitrary order.
\begin{definition}[Support and Two-Support]
  \label{def:support-and-two-support}
    We call the set of states present in a configuration $C$ the \emph{support}. That is, $\supp{C} = \{q \in [s] \,|\, C(q) \geq 1\}$. Similar, we denote the \emph{two-support} by $\tsupp{C}= \{q \in [s] \,|\, C(q) \geq 2\}$.
\end{definition}

\begin{definition}[Terminal]
  \label{def:terminal}
    We call a configuration $C$ terminal if it appears infinitely often in some weakly fair schedule. 
\end{definition}

\paragraph*{The Threshold and Partitioning Problems}

\begin{definition}[$k$-Threshold]
  Let $n$ be the population size and $k$ be a natural number.
  The $k$-threshold problem initializes each agents with the same input, and requires that each agent either outputs ``false'' if $n < k$ or ``true'' if $n \ge k$.
\end{definition}

\begin{definition}[$k$-Partitioning with $\Delta$-Balance]
    Let $k,\Delta \in \N$.
    The $k$-partitioning problem with $\Delta$-balance initializes each agent with the same input and has outputs in $0, 1 \dots k-1$; it requires to output-stabilize in a configuration $C$ such that the output partitions are $\Delta$-balanced, i.e.,
    \[
       \Big\vert \sum_{\substack{q \in [s] \\ \out{q}=p_i}} C(q) - \sum_{\substack{q \in [s] \\ \out{q}=p_j}} C(q) \Big\vert \leq \Delta \quad \text{ for all } i,j \in [k]
    \]
\end{definition}

\section{General Analysis Techniques}
\label{sec:general-analysis}

Throughout this section, we present the various techinques we apply in the analysis of, both, the lower-bounds for $k$-threshold and $k$-partitioning. All following statements consider a fixed population protocol $\mathcal{P}$ with state space $[s]$ and assume that each state is reachable from some configuration. With respect to such a protocol, we fix the value  $\mathcal{H} := 6561^s$.

\subsection{Properties of Terminal Configurations}

We first start with a simple observation about terminal configurations. Starting from any reachable configuration, we can continue the execution using a weakly fair schedule. Since the population size is fixed, only finitely many configurations are possible, so some configuration must occur infinitely often. Thus, a terminal configuration is reachable. Now, in the execution witnessing that $C_{term}$ is terminal, $C_{term}$ occurs infinitely often and must be output-stable, otherwise the protocol would not stabilize. 

\begin{observation}
  \label{obs:terminal-is-reachable}
  Fix $m \in \N$ and $C \in \N^{s}$ such that $m \transit{*} C$.
  Then, it holds that $C \transit{*} C_{term}$ for some terminal configuration $C_{term}$. 
  If the protocol reaches an output-stable configuration under any weakly fair schedule, then $C_{term}$ must be output-stable.
\end{observation}

As sketched in to introductory parts of the paper, weakly fair schedules and the notion of two-support can be leveraged to create indistinguishable schedules that imply the following result. Intuitively, this creates a configuration $C_{term} + D$ which is output-stable and also shares states with $C_{term}$. In the $k$-threshold lower-bound analysis we show that, if the protocol has too few states, arbitrary large configurations $D$ can be created such that $C_{term} + D$ is reachable but output no. In the case of $k$-partitioning, we show the existance of an imbalanced $D$, which put on top of a balanced configuration $C_{term}$ destroys the partitioning.

\begin{lemma}[Terminal Preservence]
  \label{lem:output-stable}
  \label{obs:silence}
  \label{lem:terminal-preservence}
  Let $C_{term}$ be a terminal configuration and $D$ a configuration with $\supp{D} \subseteq \tsupp{C_{term}}$.
  It holds that if $C_{term} + D$ is reachable then it is terminal.
\end{lemma}
\begin{proof}
  Let $n = |C_{\text{term}}|$ and $n' = |C_{\text{term}} + D|$ be the number of agents in configurations $C_{\text{term}}$ and $C_{\text{term}} + D$, respectively.
  For both configurations, we construct corresponding populations by fixing the agent's IDs without loss of generality: let $q_1$, $q_2$ \dots $q_s$ be the states of the considered protocol ordered in an arbitrary manner; we allocate the lowest IDs to the agents with state $q_1$ in $C_{\text{term}}$ ($C_{\text{term}} + D$); we then allocate the remaining lowest IDs to agents in state $q_2$ in $C_{\text{term}}$ ($C_{\text{term}} + D$), and so on until all agents have a unique ID in the population.
  Let $\pi$ be a weakly fair schedule on $n$ agents such that, from an initial configuration, running $\pi$ makes $C_{term}$ appears infinitely often --- $\pi$ exists by definition as $C_{\text{term}}$ is terminal.
  Since $C_{\mathrm{term}}$ appears infinitely often in $\pi$, and there are only finitely many populations corresponding to $C_{\mathrm{term}}$, there exists a population $L$ corresponding to $C_{\mathrm{term}}$ that appears infinitely often in $\pi$.
  Without loss of generality, relabel the agents so that their IDs in $L$ follow the allocation described above.
  Let $t_0$ be the first occurrence of $L$.
  Starting at time $t_0+1$, partition the schedule into successive phases $P_0$, $P_1$ \dots, closing each phase as soon as (1) every possible interaction has occurred at least once during the phase, and (2) the current population is exactly $L$.
  Every phase is finite by weak fairness and the infinite recurrence of $L$.
  Let $D$ be a configuration as described in the claim, i.e., such that $\supp{D} \subseteq \tsupp{C_{term}}$ and $C_{term} + D$ is reachable.

  Using this ID allocation, we now define the scheduler $\pi'$.
  Let $A$ be the set that contains all the subsets of agent's IDs such that the corresponding sub-configuration of $C_{\text{term}} + D$ equals $C_{\text{term}}$.
  $A$ has a finite size, we enumerate all the subsets in $A$ in some arbitrary manner: call them $a_0$, $a_1$ \dots $a_{|A|-1}$.
  The scheduler $\pi'$ is defined as follows.
  First obtain the configuration $C_{\text{term}} + D$ starting from an initial population (since it is reachable by assumption).
  Then isolate the agents with IDs in $a_0$ (the rest will not interact for now) and imitate the phase $P_0$ of schedule $\pi$ as follows: whenever an interaction $(i, j) \in [n]^2$ occurs in $P_0$, add to $\pi'$ an interaction between the agent with the $i$-th lowest ID in $a_0$ and the agent with the $j$-th lowest ID in $a_0$.
  By construction, the same state transitions happen both in $P_0$ and in the successive sub-configurations formed with the agents in $a_0$; as a result, we have the configuration $C_{\text{term}} + D$ back after this process is over.
  We then repeat a similar process for the phase $P_1$ with the agents in  $a_1$, then for $P_2$ and $a_2$, and so on.
  When we run out of elements in $A$, loop back to using the phase $P_{|A|}$ with $a_0$.

  Clearly, the configuration $C_{\text{term}} + D$ appears infinitely often.
  We are left to prove that $\pi'$ is a weakly fair scheduler.
  For that, we take two agent $i, j \in [n']^2$ with $i \neq j$ and show that they interact infinitely often.
  Let $q$ and $r$ be the states of $i$ and $j$ in $C_{\text{term}} + D$, respectively.
  In the case where both $q$ and $r$ are in $\tsupp{C_{\text{term}}}$, then there exists a sub-population $a \in A$ which contains both agents, those agents will thus interact infinitely often since infinitely many phases of $\pi$ are run on the sub-population $a$.
  Otherwise, if at least one of the agents has a state which is unique in $C_{\text{term}}$, then let $q$ be such a state and we have that $q \neq r$ since $D$ only contains states in the two-support of $C_{\text{term}}$, it therefore exists a sub-population of $A$ which contains both agents, the claim follows.
\end{proof}

\subsection{Manipulating and Pumping Potential Reachability}

A configuration with many agents in each of the states can be used the upgrade a potential reachability relationship and aid in making each of the transitions admissible. First, we show how that, given an initially sufficiently large population, such a buffer is always reachable.

\begin{lemma} [$\mathcal{Z}$-Buffer]
\label{lem:base-agents}
    Let $\mathcal{Z} \in \N$. Then, for every $m \geq \mathcal{Z}\cdot (2^{s+1} - 1)$, there exists a configuration $C_\mathcal{Z} \in \N^s$ with $C_{\mathcal{Z}} \succeq \mathcal{Z} \cdot \one $ such that $m \unit{1} \transit{*} C_{\mathcal{Z}}$.
\end{lemma}
\begin{proof}
     First, we consider the case $\mathcal{Z} = 1$ and establish a configuration that contains an agent of each state. We draw upon ideas from the authors of \cite{DBLP:conf/csr/Kozachinskiy22} and define the function $f: [s] \rightarrow \N$ that maps each state $q \in [s]$ to the smallest $n \in \N$ such that $n \unit{1} \transit{*}C$ for some $C \in \N^s$ with $C \succeq \unit{q}$.
    Recall that we only consider protocols in which each state can be reached from some initial configuration.

    We now order the states in a sequence $(q_1,q_2,q_3,...q_s)$ such that $f(q_i) \leq f(q_{i+1})$. Note that $q_1$ must be the initial state with $f(q_1)=1$. Lemma 1 from \cite{DBLP:conf/csr/Kozachinskiy22} states that $f(q_{i+1}) \leq 2f(q_i)$. This implies that $f(q_{i}) \leq 2^{i}$. Now, per definition of $f$, we have for every $i \in [s]$ that 
    \[
        f(q_i) \unit{1} \transit{*} C_{q_i} \text{ where $C_{q_i} \succeq \unit{q_i}$}.
    \]
    Consider a schedule that runs $s$ subpopulations in parallel, each with the goal of generating one state $q_i$ via transitions that only match agents in the same population. Then
    \[
        \sum_{i=1}^{s} f(q_i) \unit{1} \transit{*} \sum_{i=1}^{s} C_{q_i} \succeq \one.
    \]
    Hence, for $\sum_{i=1}^{s} f(q_i) \leq 2^{s+1}-1$ initial agents there exists a sequence of transitions that results in a configuration containing each state at least once. The same is true for populations of larger size: simply isolate $\sum_{i=1}^{s} f(q_i)$ agents and apply this sequence, while keeping any other agents idle.

    To extend this proof to $\mathcal{Z} > 1$, we partition the $m \geq \mathcal{Z} \left( 2^{s+1} - 1 \right)$ agents into $m_1,m_2,m_3,$ $...,m_{\mathcal{Z}}$ equal partitions of size such that $m_i=2^{s+1} - 1$ and a remainder partition $m_{\mathcal{Z}}$, containing the remaining agents. Earlier, we established that for all $1 \leq i \leq \mathcal{Z}$ and some $C_{1} \succeq \one$: $m_i \unit{1} \transit{*} C_1$.
    Running the corresponding schedule in isolation in each of the subpopulations and keeping the nodes in $m_{\mathcal{Z}1}$ idle, we obtain
    \[
        m\unit{1} = \sum_{i=1}^{\mathcal{Z}+1} m_i \unit{1} \transit{*} \mathcal{Z} \cdot C_1 + m_{\mathcal{Z}
    +1} \unit{1} \succeq \mathcal{Z} \one \qedhere
    \]
\end{proof}

Some potential reachability $B \wtransit{\alpha} D$ with transitions $\alpha = \{t_1,t_2, ..., t_|\alpha|\}$ implies $B \transit{\alpha} D$ if sufficiently many agents exist such that each of the transitions $t_i$ can be applied sequentially. Given a large enough buffer, this can be ensured.

\begin{lemma}[Elevating Potential Reachability]
\label{cor:reach-conversion}
    Let $B,D \in \N^s$ with $B \wtransit{\alpha} D$ for some $\alpha$. Let $A \in \N^s$ be any configuration such that $A \succeq 2|\alpha| \cdot \one$. Then, $A + B \transit{\alpha} A + D$.
\end{lemma}
\begin{proof}
    Consider an $\alpha = \{t_1,t_2,...,t_{|\alpha|}\}$. 
    Observe that any transition $t_i = \unit{c} + \unit{d} - \unit{a} - \unit{b}$ may be applied to a configuration $C$, if $C(q) \geq 2$ for all $q \in [s]$.
    Hence, it suffices to show that $(A+B) + \sum_{i=1}^{k} t_i \succeq 2 \cdot \one$ for every $0 \leq k < |\alpha|$. Since the $t_i$ model transitions they have $\geq -2$ in each coordinate. Therefore, $v_k := \sum_{i=1}^{k} t_i \succeq (-2k)\cdot \one$. Since $B$ is non-negative, $A + B \succeq A \succeq 2|\alpha| \cdot \one$ and for every $0 \leq k <|\alpha|$, we get 
    \[
        A +B + v_k \succeq A + v_k \succeq 2|\alpha| \cdot \one - 2k \cdot \one \succeq 2 \cdot \one.
    \]
    Hence, each of the transitions $(t_1,t_2,t_3,...,t_{|\alpha|})$ applied sequentially to $A+B$ is admissible. The effect of this application is $A + B + \sum_{i=1}^{|\alpha|} t_i = A +D$, because $B+ \sum_{i=1}^{|\alpha|} t_i = D$ per definition of $B \wtransit{\alpha} D$. In summary we have $A+B \transit{\alpha} A + D$.
\end{proof}

In some parts of the analysis, it is inconvenient to require such a large $\mathcal{Z}$ buffer in case $|\alpha|$ is big. The following statement bounds the required size of the buffer. Intuitively, the proof first decomposes the potential reachability (see next section for a description) and then sequentially applies \cref{cor:reach-conversion} to each split.

\begin{lemma}[Elevating With Limited Buffer]
\label{lem:reach-conversion-strong}
        Let $b \in \N,D \in \N^s$ with $b\unit{1} \wtransit{\alpha} D$ for some $\alpha$. Let $A \in \N^s$ be any configuration such that $A \succeq 2\HC \cdot \one$. Then, $A + b\unit{1}\transit{*} A + D$.
\end{lemma}
\begin{proof}   
    By \cref{cor:kdecomp} we can split $b\unit{1} \wtransit{\alpha}D$ into $b_i \unit{1} \wtransit{\alpha_i} D_i$ for $1 \leq i \leq k$, such that $b = \sum_{i=1}^{k} b_i$, $\alpha = \biguplus_{i=1}^{k} \alpha_i$ with $|\alpha_i| \leq \HC$, and $D = \sum_{i=1}^{k} D_i$. By \cref{cor:reach-conversion} we have for $1 \leq i \leq k$ that 
    \[
        A + b_i\unit{1} \transit{\alpha_i} A + D_i.
    \]
    Because $D_i \in \N^{s}$, it holds that  $A + D_i \succeq A \succeq2\HC$. Hence, we can repeat this approach and, for example, obtain for $1 \leq j \leq k$
    \[
        A + b_i \unit{1} + b_j \unit{1} \transit{\alpha_i} A + D_i + b_j \unit{1} \transit{\alpha_j} A + D_i + D_j.
    \]
    Repeating this approach $k$ times, we obtain
    \[
        A + b \unit{1} = A+ \sum_{i=1}^{k} b_i \unit{1} \transit{*} A + \sum_{i=1}^{k} D_i = A + D \qedhere
    \]
\end{proof}

This elevation approach can be repeated $\lambda \geq 1$ for arbitrary $\lambda \in \mathbb{N}$. Formally, this leads to a pumping result of the following form.

\begin{lemma}[Pumping Lemma]
\label{lem:pumping-v2}
    Let $m \in \N$ and assume that $m \unit{1} \transit{*} C_{2\HC}$ for some $C_{2\HC} \succeq 2\HC \one$.
    Let further $b \unit{1} \wtransit{*} D$ for some $b\in \N, D\in \N^s$.
    Then, it holds for every $\lambda \in \N$ that
    \[
        m\unit{1} + \lambda b \unit{1} \transit{*} C_{2\HC} +  \lambda D
    \]
\end{lemma}
\begin{proof}
    Fix $m,C_{2\HC},b,D,\lambda$ as stated in the lemma. We apply \cref{lem:reach-conversion-strong}, setting $A:=C_{2\HC}$, which allows us to elevate $b \unit{1} \wtransit{*} D$ and obtain 
    \[
     C_{2\HC} + b\unit{1}\transit{*} C_{2\HC} + D.
    \]
    Now, because $D$ is non-negative it follows that $C_{2\HC} + D \succeq C_{2\HC} \succeq 2\HC$. Therefore, we can apply \cref{lem:reach-conversion-strong} also with respect to $A:= C_{2\HC} + D$, which we use in the second step of the following chain
    \[
        (C_{2\HC} + b\unit{1}) + b\unit{1} \transit{*} (C_{2\HC} + D) + b \unit{1} \transit{*} C_{2\HC} + D + D
    \]
    A $\lambda$-fold repetition of this approach yields the desired result.
\end{proof}

\subsection{Decomposing Potential Reachability}

In this section, we investigate how to split and decompose potential reachability relationships of the form $m\unit{1} \wtransit{\alpha} C$ into smaller pieces. This may be used, for example, to limit the length of $|\alpha|$ and make \cref{cor:reach-conversion} applicable. More importantly, this enables the use of counting arguments of the sorts: if many splits exist at least one of them must fulfill the desired property. First, we show how to decompose $m\unit{1} \wtransit{\alpha} C$ into two parts.

\begin{lemma}[Decomposition]
\label{lem:decomp}
    Assume that $m \unit{1} \wtransit{\alpha}C$. Then, this potential reachability relationship can be partitioned into two. That is, there exist $m_1,m_2 \in \N$ with $m_1 + m_2 = m$, $\alpha_1,\alpha_2 \subseteq\alpha$ with  $\alpha_1 \uplus \alpha_2 = \alpha$, and $C_1, C_2 \in \N^s$ with $C_1 + C_2 = C$ such that 
    \[
        m_1  \unit{1} \wtransit{\alpha_1} C_1 \qquad \text{ and } \qquad m_2 \unit{1} \wtransit{\alpha_2} C_2
    \]
    If $|\alpha| > \HC$, it can be ensured that $1 \le |\alpha_1|,|\alpha_2|$. \\
    If $m > 2|\alpha|$ and $m\geq2$, it can be ensured that $1 \leq m_1,m_2$.
\end{lemma}
\begin{proof}
    Note, the trivial partition $m_1=m$, $m_2=0$, $\alpha_1 = \alpha$, $\alpha_2 = \emptyset$ as well as $C_1=C$ and $C_2=\zero$ is always possible. However, under certain conditions, we can ensure that the partitions are non-trivial.

    \medskip
    
    \textbf{Case 1}: We start with the assumption of $|\alpha| > \HC$. By $m \unit{1} \wtransit{\alpha}C$
    and the definition of potential reachability (\cref{def:weak-reachability}), we have $m \unit{1} + \sum_{t \in \alpha}t = C$. Therefore $v=\sum_{t \in \alpha} t = C - m \unit{1}$. Since $C \in \N^d$ is non-negative, this implies that $v(1) \leq 0$ and $v(q) \geq 0$ for all $2 \leq q \leq s$. Additionally, since $t \in \alpha$ model transitions, it follows that $\vsum{t} =0$ and therefore $\vsum{v} = \sum_{t \in \alpha} \vsum{t} =0$. In other words, the set of transitions $\alpha$ meets 
    the requirements put on $V$ by \cref{lem:vector-partitioning} in \cref{app:aux-linear-algebra-results}. Additionally, as we assume $|\alpha| > \HC = 6561^s = 9^{4s}$ and $t \in \alpha$ encode transitions, it follows that $\norm{t} \leq 4$. Therefore, $|\alpha| > 9^{s \max_{t \in \alpha}{\norm{t}}}$. Hence, $\alpha$ is large enough to be partitioned via \cref{lem:vector-partitioning}.

    The lemma states that $\alpha$ can be split into non-empty sub(multi)sets $\alpha_1,\alpha_2$ such that for $i \in \{1,2\}$: $w_i = \sum_{t \in \alpha_i} t$ has $\vsum{w_i} = 0$ and $w_i(1) \leq 0$ and $w_i(q) \geq 0$ for $q \geq 2$.
    We partition $m = m_1 + m_2$ with $m_1 = -w_1(1)$ and $m_2 = m - m_1 = m + w_1(1)$. Clearly $m_1 \geq 0$ because $w_1(1) \leq 0$. Furthermore, $m_2 \geq 0$ because  
    \begin{align}
    \label{eq:decomp1}
        C = m\unit{1} + \sum_{t\in \alpha} t = m\unit{1} + w_1 + w_2  \quad &\Rightarrow \quad C(1) = m + w_1(1) + w_2(1) \nonumber\\ 
        &\Rightarrow \quad  m + w_1(1) = m_2 = C(1) - w_2(1) \geq 0
    \end{align}
    For the inequality in the last step, we used that $C(1) \geq 0$ because $C \in \N^s$ and $w_2(1) \leq 0$.
    It remains to show that our selection of $\alpha_1,\alpha_2,m_1$ and $m_2$ allows for valid $C_1 \in \N^s$ and $C_2 \in \N^s$ with $C=C_1 + C_2$.
    For $C_1 = m_1\unit{} + w_1$ we have $C_1 (1) = m_1 + w_1(1) = -w_1(1) + w_1(1) = 0$ and $C_1(q) = w_1(q) \geq 0$ for $q \geq 2$. Therefore $C_1 \in \N^s$. On the other hand, for $C_2 = m_2 \unit{1} + w_2$ we have $C_2(1) = m_2 + w_2(1) \overset{\ref{eq:decomp1}}{=} C(1) \geq 0$ and $C_2(q) = w_2(q) \geq 0$ for $q \geq 2$. Therefore $C_2 \in  \N^s$.
    Finally, note that $C_1 + C_2 = m_1 \unit{1} + m_2\unit{1} + w_1 + w_2 = m\unit{1} + \sum_{t \in  \alpha}t = C$.

    \medskip

     \textbf{Case 2}: This time we assume $m > 2|\alpha|$ and $m\geq 2$. If $\alpha = \emptyset$, then $C=m\unit{1}$ and $m \unit{1} \wtransit{\emptyset} m \unit{1}$ can easily be split into $(m-1)\unit{1} \wtransit{\emptyset} (m-1)\unit{1}$ and $1\unit{1} \wtransit{\emptyset} 1\unit{1}$. In the remainder, we consider the more interesting case of $|\alpha| \geq 1$. We set $m_1=2|\alpha|,m_2=m-m_1\geq1$ as well as  $\alpha_1=\alpha$ and $\alpha_2=\emptyset$. Defining $C_1 := m_1 \unit{1} + \sum_{t\in\alpha_1} t$ we have $C_1(q)=C(q) \geq 0$ for $q\geq 2$ and $C_1(1) = \sum_{t \in \alpha} t(1) + 2|\alpha|$. Because $t \in \alpha$ model transitions and therefore $t(1) \geq -2$ it follows that $C(1) \geq -2|\alpha| +2|\alpha| = 0$. Hence, $C_1 \in \N^s$ and  $m_1 \unit{1}\wtransit{\alpha_1} C_1$. Similar, for $C_2 : = m_2 \unit{1}$ it holds that $m_2 \unit{1} \wtransit{\emptyset} m_2 \unit{1} =C_2$. Finally, note that $C_1 + C_2$ indeed sum to $C$, i.e., $C_1+C_2= m_1 \unit{1} + m_2 \unit{1} + \sum_{t \in \alpha_1} t = m \unit{1} + \sum_{t \in \alpha} t = C$ 
\end{proof}

A recursive application of the above immediately yields the following statement.

\begin{corollary}[$k$-fold Decomposition]
\label{cor:kdecomp}
    Assume that $m \unit{1} \wtransit{\alpha}C$. Then, there exists $k \in \N$ such that this reachability relationship can be split into $m_i \unit{1} \wtransit{\alpha_i} C_i$, $1 \leq i \leq k$, such that 
    
    \begin{enumerate}
        \item $\sum_{i=1}^{k} m_i = m$ with $0 \leq m_i \leq 2 \HC$ for all $1 \leq i \leq k$, and 
        \item $\biguplus_{i=1}^{k} \alpha_i = \alpha$ with $|\alpha_i| \leq \HC$ for all $1  \leq 1 \leq k$, and
        \item $\sum_{i=1}^{k} C_i = C$.
    \end{enumerate}
\end{corollary}
\begin{proof}
    Follows from repeated application of \cref{lem:decomp}. First, by splitting into parts that all fulfill $|\alpha_i| \leq \HC$. Then, further splitting each of these until all $m_i \leq  2\HC$. 
\end{proof}

The following statement is established via a counting argument. If the initial population $m$ is large enough, then some split of $m \unit{1} \wtransit{\alpha} C$ must have certain properties.
In our analysis of $k$-threshold and $k$-partitioning we will select $S = \tsupp{C}$. Hence, the statement will imply that 
there must be a split $b \unit{1} \wtransit{\alpha} D$ where $D$ has $\supp{D} \subseteq \tsupp{C}$.

\begin{lemma}[Splits in $S$]
\label{lem:shortsplit}
\label{lem:complete-split}
    Let $m \in \mathbb{N}, C \in \mathbb{N}^s$ and $S \subseteq [s]$. Assume that $m \unit{1} \wtransit{\alpha} C$ for some multiset of transitions $\alpha$. Furthermore, assume that  $m > 2\HC \cdot C([s] \setminus S)$.

    Then, there exists $b \geq 1$, $D \in \mathbb{N}^{s}$ and submultiset $\beta \subseteq \alpha$ such that $b \unit{1} \wtransit{\beta} D$ with $D([s] \setminus S) = 0$.
    Additionally, if $\alpha$ contains each transition at least $L=C([s] \setminus S)\cdot \HC + 1$ many times, then $\beta$ contains each transition at least once.
\end{lemma}

\begin{proof}

    Fix $m,C,S,\alpha$ as in the lemma's statement.
    We apply Corollary~13 to decompose
    $m\unit{1} \wtransit{\alpha} C$.
    It implies for some $\ell \in \mathbb{N}$ that
    \[
        m = \sum_{i=1}^{\ell} m_i,
        \qquad
        C = \sum_{i=1}^{\ell} C_i,
        \qquad
        \alpha = \biguplus_{i=1}^{\ell} \alpha_i,
    \]
    where $0 \leq m_i \leq 2 \HC$, $|\alpha_i| \leq \HC$, and $m_i\unit{1} \wtransit{\alpha_i} C_i$ for $1 \leq i \leq \ell$. 
    We call a split bad if $C_i([s] \setminus S) \geq 1$,
    otherwise call it good. Let
    $B := \{i \in [\ell] \mid C_i([s] \setminus S) \geq 1\}$ and 
    $G := [\ell] \setminus B$. Each bad split contributes at least one agent in a state outside $S$, hence, 
    \[
        C([s] \setminus S)
        = \sum_{i=1}^{\ell} C_i([s] \setminus S)
        \geq \sum_{i \in B} 1
        = |B|.
    \]
    Therefore, the bad splits contain
    at most
    \[
        \sum_{i \in B} m_i \leq 2 \HC |B| \leq 2 \HC C([s] \setminus S)
    \]
    agents and at most $ \sum_{i \in B} |\alpha_i| \leq \HC|B| \leq \HC \cdot C([s] \setminus S)$ transition occurrences.
    We now combine all good splits, that is, 
        $b := \sum_{i \in G} m_i,
        D := \sum_{i \in G} C_i,
        \beta := \biguplus_{i \in G} \alpha_i$.
    Summing their potential reachability relationships gives
    \[
        b\unit{1} + \sum_{t \in \beta} t
        =
        \sum_{i \in G}
        \left(
            m_i\unit{1} + \sum_{t \in \alpha_i} t
        \right)
        =
        \sum_{i \in G} C_i
        = D.
    \]
    Hence, $b\unit{1} \wtransit{\beta} D$.
    Since all combined splits are good, it follows that
    $D([s] \setminus S) = 0$. Furthermore,
        $m \geq b
        = m - \sum_{i \in B} m_i
        \geq m - 2 \HC C([s] \setminus S)
        > 0$
    which establishes the first part of the statement.

    Finally, observe that  $|\alpha \setminus \beta|
        = \sum_{i \in B} |\alpha_i|
        \leq \HC \sum_{i \in B} 1 \leq  \HC C([s] \setminus S)$.
    If $\alpha$ contains each transition at least $L = C([s] \setminus S)\cdot\HC + 1$ times, then $|\alpha \setminus \beta| \leq L-1$. Hence, obtaining $\beta$ from $\alpha$ removes at most $L-1$ transitions total. Therefore at least one of each transition must remain in $\beta$.
\end{proof}

\section{$k$-Threshold Lower Bound}
\label{sec:analysis-threshold}

\begin{theorem} [Lower Bound]
    Fix $k \in \mathbb{N}$. Any population protocol that solves the $k$-threshold problem against a weakly fair scheduler must have $\Omega(\log k)$ states.
\end{theorem}

\begin{proof}
    Consider a protocol $\mathcal{P}$ that solves the $k$-threshold problem for some fixed $k$ using states in $[s]$. Recall that $\HC=6561^s$. We focus on an initial population with $m = 2\mathcal{H} \cdot (2^{s+1}-1)$ agents and distinguish two cases.
    
    If $m \geq k$, then $k \leq 2\cdot 6561^s \cdot (2^{s+1} - 1)$ which immediately implies the desired bound $s = \Omega(\log k)$.
 By \cref{lem:base-agents}, it follows that $m \unit{1} \transit{*} C_{2\HC}$, 
    where $C_{2\HC}$ is a configuration that contains every state at least $2\HC$ times. Additionally, because the protocol $\mathcal{P}$ correctly solves $k$-threshold and $m < k$ it must hold that 
    \begin{equation}
        m \unit{1} \transit{*} C_{2\HC} \transit{*} C_{term} 
    \end{equation}
    where $C_{term}$ is some terminal and output-stable configuration in which all states output \texttt{no}.

        We will use this later in the proof. First, we use \cref{lem:shortsplit}. We set $C:=C_{term}$ and choose $S := \tsupp{C_{term}}$. Note that $C([s] \setminus S) \leq s$ because $[s] \setminus S$ per definition consists only of states that have at most one agent in them. 
        Therefore, $m = 2\HC (2^{s+1} - 1) > 2\HC s \geq  2\HC \cdot C([s] \setminus S)$ holds for our selection of $m$, fulfilling the requirement of \cref{lem:shortsplit}. It states that there exists $b \geq 1$ such that for some multiset of transitions $\beta$ we have $b\unit{1} \wtransit{\beta}  D.$
        Now we apply the Pumping \cref{lem:pumping-v2}, it implies for every $\lambda \in \N$ that 
        \[
            m\unit{1} + \lambda b\unit{1} \transit{*} C_{2\HC} + \lambda D.
        \]
        
        Finally, since $C_{2\HC} \transit{*} C_{term}$, it follows that $m \unit{1} + \lambda b \unit{1} \transit{*} C_{term} + \lambda D$. Because $\supp{\lambda D} \subseteq S=\tsupp{C_{term}}$, it follows from \cref{obs:silence} that $C_{term} + \lambda D$ is terminal and therefore output-stable. Furthermore, we are in the case $m < k$. Therefore every state present in $C_{term}$ must output \texttt{no}. Because $C_{term} + \lambda D$ shares states with $C_{term}$, all states in this configuration must output ``false''. Hence, there exists a schedule such that the $(m + \lambda)$ initial agents reach an output-stable \texttt{no} configuration.
        This implies that the protocol $\mathcal{P}$ is incorrect, because for large $\lambda \in \N$, $(m+\lambda b)$ agents should output ``true''.
        Therefore, the case $m < k$ leads to a contradiction. \qedhere%
\end{proof}

\section{$k$-Partitioning Lower Bound for $k\geq 2$}
\label{sec:analysis-partitioning}

\begin{theorem}
\label{thm:k-partitioning}
    Fix $k \geq 2, \Delta \in \mathbb{N}$. Any population protocol that solves the $k$-partitioning with $\Delta$-balance problem against a weakly fair scheduler must have at  least $2k-1$ states.
\end{theorem}

To show this result, we first need to establish various tools.
Throughout this section, we fix a protocol $\mathcal{P}$ that correctly solves $k$-partitioning with $\Delta$-balance using $s$ states. Recall that we only consider protocols in which each of the states is reachable from some initial configuration.
All following statements about transition vectors are defined with respect to this fixed protocol.
The analysis culminates in the proof of \cref{thm:k-partitioning}, stated at the end of this section. 
We introduce a notion that enables us to refer to (im)balanced configurations.

\begin{definition}[$\mathcal{X}$-balanced Configuration]
    We call a configuration $C \in \N^s$ $\mathcal{X}$-balanced for some $\mathcal{X} \in \N$ if for any $i,j \in [k]$
    \[
       \Big\vert \sum_{\substack{q \in [s] \\ \out{q}=p_i}} C(q) - \sum_{\substack{q \in [s] \\ \out{q}=p_j}} C(q) \Big\vert \leq \mathcal{X}.
    \]
    A configuration that is $0$-balanced is also called \emph{perfectly balanced}.
\end{definition}

The follow is a central result in our analysis and a consequence of the Pumping \cref{lem:pumping-v2}. Both, the lower-bounds for $k \geq 2$ and $k=3$ will make use of the following statement to establish contradictions. Intuitively, if the protocol has too few states, then $b \unit{1} \wtransit{*} D$ with imbalanced $D$ can be enforced. However, as shown in the next statement, this is impossible.
We will also use this result in our proof of the tightened lower-bound for $k=3$.

\begin{lemma}  
\label{lem:imbalanced-on-silent}
     Let $m \in \N$ and assume $m \unit{1} \transit{*} C_{2\HC} \transit{*} C_{term}$ for $C_{2\HC} \succeq 2\HC \one$ and a terminal configuration $C_{term}$. 
    Then, there cannot exist $b\in \N$  with $b \unit{1} \wtransit{*} D$ such that $\supp{D} \subseteq \tsupp{C_{term}}$ and $D$ is not perfectly balanced.
\end{lemma}

\begin{proof}
    We assume such a $b \unit{1} \wtransit{*} D$ exists and show that this can lead to the protocol being incorrect.
    We apply \cref{lem:pumping-v2} for some $\lambda \in \N$ to obtain 
    \[
        (m + \lambda b) \cdot \unit{1} \transit{*} C_{2\HC} + \lambda D \transit{*} C_{term} + \lambda D.
    \]
    By the correctness of the protocol, $C_{term}$ must be a $\Delta$-balanced configuration because it is output-stable. Since $D$ is not balanced, choosing $\lambda = (2\Delta + 1)$ suffices to ensure that  $C_{term} + \lambda D$ is not $\Delta$-balanced anymore. Finally, it follows from \cref{obs:silence} that $C_{term} + \lambda D$ is terminal and therefore output-stable, implying that the protocol indefinitely outputs an incorrect result for some schedule.
\end{proof}

The following definition formalizes the change in state frequency to some configuration when applying transitions from a fixed set $T$. The number of times each transition is applied is encoded in a count vector $x \in \N^s$.

\newcommand{\eff}[1]{\text{eff}_T(#1)}
\begin{definition}[Transition Effect]
    Consider a set of transition vectors $T = \{t_1,t_2, ..., t_\ell\}$. 
    The \emph{count vector} $x \in \mathbb{N}^{\ell}$ has an effect of 
    \[
        \eff{x} = \sum_{i=1}^{\ell} x(i) \cdot t_i. 
    \]
    We say $T$ has \emph{unique effects} if, for $x,y \in \N^{\ell}$, $\eff{x} = \eff{y} \Rightarrow x=y$.
\end{definition}

The proof strategy for the lower-bound is to show that there exists a 
$T$ with unique effects that fulfills $(s-1) / 2 \leq |T| \leq s-k$, which implies the desired bound on $k$.
We start with the lower-bound. Note that the statement is not specific to protocols solving the $k$-partitioning problem. It applies to arbitrary protocols for which each state is reachable.
\begin{lemma}
\label{lem:t-independent-lower-bound}
    There exists a set of transition vectors $T$ that has unique effects and $|T| \geq \lceil (s-1) / 2\rceil$
\end{lemma}

\begin{proof}
    We construct a sequence $V_0 \subset V_1 \subset V_2 \subset \dots V_{\ell} = [s]$ of discovered state sets, and a corresponding sequence of transition sets $T_0 \subset T_1 \subset \dots T_{\ell}=T$.

    The idea is that, over all possible numbers of initial agents and applications of transitions in $T_i$, the states $V_i$ can be reached. We start with $T_0 = \emptyset$ and $V_0 = \{1\}$. The initial state clearly can be discovered without applying any transition.
    Now, suppose $V_{i} \not = Q$. Then, there must be a transition 
    with $\delta(a_i,b_i) =(c_i,d_i)$ such that $a_i,b_i \in V_{i}$ and $\{c_i,d_i\} \setminus V_{i} \not = \emptyset$.
    To see this, choose some state in $Q \setminus V_i$. There must be an execution that reaches this state from some number of initial agents. Consider the first step of that execution that produces a state outside of $V_i$. Immediately before that step, all agents were in a state of $V_i$, so that transition must have the desired property of $a_i,b_i \in V_i$.
    Add this transition to $T_i$ to create $T_{i+1}$ and set $V_{i+1} = V_i \cup\{c_i,d_i\}$. 

    As $|V_{i+1}| \leq |V_i| + 2$, $|V_0| = 1$ and $|V_\ell| = s$, it follows that $s \leq 1 + 2\ell$. Because we add one transition in each step, it follows that $|T_\ell| = \ell \geq (s-1) / 2$ as desired.
    We now prove that $T$ has unique effects. Fix a step $i$ and a state $q_i \in V_{i+1} \setminus V_i$ discovered in that step by the corresponding transition $t_i$. As $q_i$ was not discovered before, it holds that $t_i(q_i) > 0$ and $t_j(q_i) = 0$ for every $j < i$.
    Now suppose the effects are not unique. That is
    \[
        \eff{x} = \sum_{i=1}^{\ell} x(i) t_i = \sum_{i=1}^{\ell} y(i) t_i = \eff{y} \quad \text{ for } x,y \in \N^s, x \not = y.
    \]
    Let $r$ be the largest index with $x(r) \not = y(r)$. Hence at coordinate $q_r$, 
    \[
        0 = \sum_{i=1}^{\ell} (x(i) - y(i)) t_i(q_r) = (x(r) - y(r)) t_r(q_r)
    \]
    Here, the terms with $i > r$ vanish because $x(i) = y(i)$ per definition of $r$. The terms with $i < r$ vanish, because $t_i(q_r) = 0$ holds for $i < r$ as shown earlier. This leads to a contradiction because $t_r(q_r) > 0$ and $x(r)-y(r) \neq 0$ imply 
    \[
    0 \not = (x(r) - y(r)) \cdot t_r(q_r) \qedhere
    \]
\end{proof}

Before we show the upper-bound of $|T| \leq s-k$ we need the following helper lemma. The proof of this upper-bound will involve manipulating a potential reachability relationship.
The following statement gives us $b \unit{1}\wtransit{\alpha} D$ such that $\alpha$ contains each transition at least once.

\begin{lemma}
\label{lem:k-part-balanced-d}
    For every large enough $m \in \N$, there exists a configuration $C_{2\HC} \succeq 2\HC \one$ and a terminal configuration $C_{term}$ such that $m \unit{1}\transit{*} C_{2\HC} \transit{*} C_{term}$. Furthermore, a potential reachability relationship $b \unit{1}\wtransit{\alpha} D$ exists such that 
    \begin{enumerate}
        \item $b \geq 1 \in \N$
        \item $\alpha$ contains each transition at least once
        \item $\supp{D} \subseteq \tsupp{C_{term}}$.
    \end{enumerate}
\end{lemma}
\begin{proof}
    Consider an arbitrary $m > 2s^2L \cdot (2^{s+1} - 1)$ for $L:= s \HC + 1$.
    Per \cref{lem:base-agents}, it follows that \begin{equation}
    \label{eq:kpart1}
        m\unit{1} \transit{*} C_{2s^2L} \quad \text{ for some $C_{2s^2L} \succeq 2s^2L  \one$}.
    \end{equation}

    We now apply the set of transitions $\beta$, which contain each individual transition $L$ many times. The domain of the transition function  $\delta: [s] \times [s] \rightarrow [s] \times [s]$ is of size $s^2$. Hence, $|\beta| = s^2L$. Each transition $t \in \beta$ is bounded below by $(-2) \cdot \one$ and therefore can be applied to the buffer one-by-one. Formally, this follows from the constraint on $m$ and $C_{2s^2L} (q) \geq 2|\beta|$ for all $q \in [s]$. Hence, 
    \begin{equation}
    \label{eq:kpart2}
        C_{2s^2L} \transit{\beta} A \quad \text{ for some configuration $A$}.
    \end{equation}
    Furthermore, as we consider a fixed protocol that eventually must stabilize, it follows that $A \transit{*} C_{term}$ for some terminal and output-stable configuration (see \cref{obs:terminal-is-reachable}). Combining this with (\ref{eq:kpart1}) and (\ref{eq:kpart2}), we have that $m\unit{1} \transit{\alpha} C_{term}$ for some $\alpha$ that contains each transition at least $L$ times. Define now $S:= \tsupp{C_{term}}$. We apply \cref{lem:complete-split} and note that the requirements on $m$ and $L$ are fulfilled because $C_{term}([s] \setminus S) \leq s$ per definition of $S$. The lemma states that there exists  
    \[
        b\unit{1} \wtransit{\gamma} D,
    \]
    such that $b\geq1$, $\supp{D} \subseteq S = \tsupp{C_{term}}$ and $\gamma$ contains each transition at least once.
\end{proof}

To show this statement, we assume otherwise and construct a contradiction.
The idea is to apply \cref{lem:k-part-balanced-d} and obtain 
$b \unit{1}\wtransit{\alpha} D$, where $\alpha$ contains each transition at least once and $D$ is perfectly balanced by \cref{lem:imbalanced-on-silent}.
This is then repeated $\lambda$ times for a large $\lambda = 4 \ell \tau \in \mathbb{N}$: $\lambda b \unit{1}\wtransit{\lambda \alpha} \lambda D$.
Transitions are then added and removed from $\lambda \alpha$ to modify $\lambda D$ into an unbalanced configuration, while still ensuring that the potential reachability remains intact. Such modifications are only possible under the assumption $|T| > s - k$. The existence of such a potential reachability relationship yields a contradiction by  \cref{lem:imbalanced-on-silent}.

\begin{lemma}
\label{lem:t-independent-upper-bound}
    Let $T$ be a set of transition vectors. If $T$ has unique effects, then $|T| \leq s - k$.
\end{lemma}
\begin{proof}
    Let $T=\{t_1,t_2, ..., t_\ell\}$ have unique effects. By contradiction we assume that $\ell \geq s-k + 1$. Fix some large $m \in \N$ for which \cref{lem:k-part-balanced-d} applies. We obtain that $m \unit{1} \transit{*} C_{2\HC} \transit{*} C_{term}$ for some terminal and output-stable configuration $C_{term}$. Furthermore, there must be $b\unit{1} \wtransit{\alpha} D$, $b\geq 1$, such that $\alpha$ contains each transition at least once and $\supp{D} \subseteq \tsupp{C_{term}}$. Since $b \geq 1$ and $D$ is perfectly balanced by \cref{lem:imbalanced-on-silent} there must be a set of states $\mathcal{R} = \{r_1,r_2,r_3,...,r_k\}$ in $D$ such that $r_i$ outputs partition $i$. Let $\overline{\mathcal{R}}$ denote the set containing the remaining $s-k$ states.

    The idea is, because $\ell \geq s-k + 1$, we have many ``powerfull'' transitions. This allows us to remove from and add transitions to $\alpha$ such that an imbalanced configuration with support in   $\tsupp{C_{term}}$ is created. By \cref{lem:imbalanced-on-silent}, this is impossible.

    Consider a fixed $\tau >(4\ell)^{s-k} \in \N$ and a fixed bounded count vector $x \in [0, \tau]^\ell$ together with its effect $\eff{x} = \sum_{i=1}^{\ell} x(i) t_i$. 
    Intuitively, $\eff{x}(q)$ describes the change to state $q \in [s]$ when the transitions in $T$ according to the count vector $x$.
    Since, $t_i \in [-2,2]^s$ are transitions, each coordinate $q \in [s]$ lies in the range $\eff{x}(q) \in [-2\ell \tau,2\ell \tau]$. Hence, there are at most $(4\ell \tau+1)^{s-k}$ different values for the effect of $x$, constrained to states  $\overline{\mathcal{R}}$. Now we perform a counting argument. There are $(\tau+1)^\ell$ possible values for $x$ and at most $(4\ell\tau +1)^{s-k}$ outcomes for the coordinates in $\overline{R}$. Assume that we choose $\tau \geq (4\ell)^{s-k}$. Per choice of $\tau$ and $\ell$, we have 
    \[
        (\tau+1)^{\ell} \geq (\tau+1)^{s-k+1} >(4\ell \tau+1)^{s-k}.
    \]
    By the pigeonhole principle, there must be $x,y \in [0,\tau]^{\ell}$ with $x \neq y$ that have the same effect on states in $\overline{\mathcal{R}}$, i.e., $\eff{x}(q) = \eff{y}(q)$ for all $q \in \overline{R}$.

    Now, consider $\eff{x} - \eff{y}$. Intuitively, this describes the effect of applying transitions in $T$ according to count vector $x$ and then reverting the transitions given by $y$. Of course, we cannot simply revert a transitions $t$, however, omitting $t$ in a schedule that previously included $t$, has the same effect. By our selection of $x,y$ we know the following:
    \begin{enumerate}
        \item $\eff{x}(q) - \eff{y}(q) = 0$ for $q \in \overline{\mathcal{R}}$. That is, only states in $\mathcal{R}$ are impacted
        \item $\vsum{\eff{x}} = \vsum{\eff{y}} = 0$. This follows because each transition vector $t_i$ has $\vsum{t_i} = 0$, so combinations of these vectors have zero sum.
        \item $\eff{x}(r_i) - \eff{y}(r_i) \neq \eff{x}(r_j) - \eff{y}(r_j)$ for some $r_i,r_j \in \mathcal{R}$. Because $T$ has unique effects, this implies that $\eff{x}(q) \neq \eff{y}(q)$ for some $q \in [s]$. By 1., $q \not \in \overline{\mathcal{R}}$. Hence, $\eff{x}(r_i) - \eff{x}(r_i) \neq 0$ for some $r_i \in \mathcal{R}$. Because of 2., there must be a different $r_j \in \mathcal{R}$ with a different value for this quantity.
    \end{enumerate}
    Intuitively, we want to take the balanced configuration $D$ and make it imbalanced by modifying the schedule $\alpha$ that created $D$ such that it results into $D + \eff{x} - \eff{y}$, which is imbalanced by 1., 2. and 3.

    We cannot achieve this with $D$ directly, however, consider a repeated application of the potential reachability relationship $b\unit{1} \wtransit{\alpha} D$, i.e., 
    \[
        4\ell \tau \cdot b \unit{1} \wtransit{4\ell \tau \cdot \alpha} 4\ell \tau \cdot D.
    \]
    Per assumption (1), $4\ell \tau \cdot \alpha$ contains each transition at least $4 \ell \tau$ times. We now add transitions given by count vector $x$ and remove those given by count vector $y$:
    \[
        \beta = \left(4\ell \tau\alpha \setminus \biguplus_{i=1}^{\ell} y(i) \cdot  \{t_i\}\right) \biguplus \left( \biguplus_{i=1}^{\ell} x(i) \cdot \{t_i\} \right)
    \]
    Note $4\ell \tau\alpha$ contains sufficiently many copies of each transition to absorb the removal given by $y$. That is, $4\ell \tau\alpha$ contains each transition $4 \ell \tau$ many times and the multiplicities $y(i) \leq \tau$.
    The impact of replacing $4\ell \tau\alpha$ by $\beta$ is described by $\eff{x} - \eff{y}$. That is,
    \begin{equation}
    \label{eq:kpartXX}
        4 \ell \tau\cdot b\unit{1} \wtransit{\beta} 4\ell \tau \cdot D + \eff{x} - \eff{y}.
    \end{equation}
    To properly establish a potential reachability relationship (see \cref{def:weak-reachability}), the right-hand side must be non-negative. Indeed, observe that $\eff{x}(q)-\eff{y}(q) \neq 0$ only occurs for $q \in \mathcal{R}$ (see 1. above).  Each such $q$ is, per definition of $R \subseteq \supp{D}$, also present in $D$. Therefore $4\ell \tau \cdot D$ contains each such state at least $4 \ell \tau$ times. On the other hand $\eff{x}(q) - \eff{y}(q) \geq  -4\ell\tau$ because $\eff{x}(q),\eff{y}(q) \in [-2\ell\tau,2\ell\tau]$. Hence, $4\ell \tau \cdot D$ can absorb the addition of $\eff{x} - \eff{y}$ and remain non-negative.

    Consider the balance of $D' = 4\ell \tau \cdot D + \eff{x} - \eff{y}$. As established earlier, $D$ is perfectly balanced. However, $\eff{x} - \eff{y}$ modifies the state counts of at least two partitions  in a different magnitude (see points 1. and 3. above). Combined into $D'$, the result cannot be perfectly balanced. Since $\supp{D'} \subseteq \supp{D} \subseteq \tsupp{C_{term}}$, the relationship in  (\ref{eq:kpartXX}) contradicts \cref{lem:imbalanced-on-silent}.
\end{proof}

\begin{proof}[Proof of \cref{thm:k-partitioning}]
    By \cref{lem:t-independent-lower-bound} and \cref{lem:t-independent-upper-bound} there exists a $T$ that fulfills $(s-1) / 2 \leq |T| \leq s-k$. This is only possible if $s \geq 2k -1$.
\end{proof}

\section{$k$-Partitioning Lower Bound for $k=3$}
\label{sec:analysis-partitioning-k3}

\begin{theorem}
\label{thm:k-part-k3}
    Fix $\Delta \in \mathbb{N}$. Any population protocol that solves the $3$-partitioning with $\Delta$-balance problem against a weakly fair scheduler must have at least $6$ states.
\end{theorem}

The proof of this statement requires several helper lemmas and is given at the end of this section.
We know by \cref{thm:k-partitioning} that $3$-partitioning cannot be solved with 4 or less states. 
We assume the existance of a fixed protocol $\mathcal{P}$ that solves $3$-partitioning with exactly $s=5$ states and show that this is impossible.
Hence, $3$-partitioning requires $>2k-1$ states, which highlights a dichotomy: partitioning for values of $k=2^{\ell}$ with $\ell \in \mathbb{N}$ can be solved with $2k-1$ states, but other values for $k$ exist for which this is impossible.

The analysis is largely focused on the initial transition $\delta(1,1)$ (recall that $1 \in [s]$ is the initial state).
By distinguishing various cases, we constrain this transition via \cref{lemma:k3-initial-transition,lem:k3noa}.
In the proof of \cref{thm:k-part-k3} we show that these constraints imply the existence of a weakly fair schedule that leads to an imbalanced and therefore incorrect outcome.

\begin{lemma}
\label{lemma:k3-initial-transition}
    Consider any $m > \max \{2\HC\cdot (2^{s+1} - 1), 15 + 2\Delta\}$. By \cref{lem:base-agents}, it holds that $m \unit{1} \transit{*} C_{2\HC} \transit{*} C_{term}$ for some $C_{2\HC} \succeq 2\HC \one$ and output-stable $C_{term}$.

    The initial transition $t = \unit{a} + \unit{b} - 2\unit{1}$ has $a \not \in \tsupp{C_{term}} \cup \{1\}$ and $b \in \tsupp{C_{term}}$.
    Furthermore, it holds that $|\tsupp{C_{term}}| = 3$ and $[s] \setminus \tsupp{C_{term}} = \{1,a\}$.
 \end{lemma}
 \begin{proof}
    First, note that a non-trivial transition $\delta(1,1) = (a,b)$ where $a \neq 1$ or $b \neq 1$ must exist. Otherwise, the initial configuration could never change.

    \medskip
    We abbreviate $S := \tsupp{C_{term}}$ and start by showing $a \not \in S \cup \{1\}$. We assume that, both, $a,b \in S \cup \{1\}$ and show that this would cause the protocol to be incorrect. We distinguish four cases: (1) $a =1$ and $b=1$, (2) $a \neq 1$ and $b =1$, (3) $a = 1$ and $b \neq 1$, and (4) $a \neq 1 $ and $b \neq 1$.
    We already know that (1) would cause the protocol to fail. For case (2), we consider $t$ as a vector. In this case,  $t= \unit{a} - \unit{1}$. Hence, 
    \[
        \unit{1} \wtransit{ t} \unit{a}
    \]    
    Per assumption of case (2) we have that $a \in S$ and therefore the right-hand side has support in $S$ and is not perfectly balanced (since it only consists of a single state). By \cref{lem:imbalanced-on-silent} this is impossible.
    Case (3) follows from case (2) be exchanging $a$ with $b$.
    In the remaining case (4), we have $a,b \in S$. Hence, 
    $2\unit{1} \transit{t} \unit{a} + \unit{b}$, which also implies $2\unit{1} \wtransit{t} \unit{a} + \unit{b}$. The right-hand side has support in $S$ and is imbalanced. \cref{lem:imbalanced-on-silent} yields a contradiction.

    \medskip

    After exhausting all cases, we deduce that $a \not \in S \cup \{1\}$ or $b \not \in S \cup \{1\}$ must hold. W.l.o.g we assume that $a \not \in S \cup \{1\}$ and use this later to show $b \in S$. Because $m \geq 15 + 2\Delta$, it must hold that $|S| \geq 3$. Per choice of $m$, since $C_{term}$ is $\Delta$-balanced, each of the $3$ partitions must be output by at least $6$ agents. The protocol only has $5$ states. From the pidgeonhole principle, it follows that for each partition there exists a state that is shared by at least two agents and outputs this partition. These states appear in $S$, therefore $|S| \geq 3$. We showed earlier that $a \not \in S$ and $a \neq 1$. We now show that $1 \not \in S$. Assume $1 \in S$. Trivially, $\unit{1} \wtransit{\emptyset} \unit{1}$ and the right-hand side has support in $S$. 
    \cref{lem:imbalanced-on-silent} again yields a contradiction. Hence, for the 5 states of the protocol, it must hold that $[s] = \{1,a\} \cup S$ with $|S| = 3$.

    Lastly, we show that $b \in S$. We assume otherwise and show that this yields a contradiction. Under this assumption, $b=1$ or $b=a$ must hold, implying that $t = \eta\unit{a} - \eta\unit{1}$ for $\eta \in \{1,2\}$.
    Starting from an initial configuration and applying just $t$, we can never reach a configuration with states outside $\{1,a\}$. However, for large enough population sizes, another state must be reachable to allow the agents to output 3 distinct partitions. Therefore, there must be a transition $t'$, which takes inputs only in $\{1,a\}$ and outputs at least one state in $S$. Note that at least one input must be $a$, since the input $(1,1)$ is already reserved for $t$.
    For the first case, assume $t'$ outputs $u,v\in S$ (possibly $u=v$). Then, for $x_u \in \{0,1,2\}$ and $x_{a} \in \{1,2\}$, we have 
    \[
        t' = x_u  \unit{u} + (2 - x_u) \unit{v} - x_a \unit{a} - (2 - x_a) \unit{1}.
    \]
    However, from $2 \eta$ agents we can then reach the following configuration 
    \[
     2 \eta\unit{1} = \eta(2 - x_{a}) \unit{1} + \eta x_{a}\unit{1} \wtransit{x_a \cdot \{t \}} \eta(2-x_a) \unit{1} + \eta x_{a}\unit{a} \wtransit{\eta  \cdot \{t'\}} \eta x_u \unit{u} + \eta (2-x_{u}) \unit{v}.
    \]
    Call the configuration on the right-hand side $D'$. It consists only of states in $S$. As $D'$ has $|\supp{D'}| < 3$ it cannot be perfectly balanced. This contradicts the statement in \cref{lem:imbalanced-on-silent}.
    In the remaining case $t'$ has exactly one output $u \in S$. The other output lies in $\{1,a\}$. The possibilities are $\delta(a,a) = (u,1)$, $\delta(a,a) = (u,a)$, $\delta(1,a) = (u,1)$ and $\delta(1,a) = (u,a)$ (and also the variants where the elements of each tuple are swapped). Hence $t'= \unit{v}  - x_{a} \unit{a} - (1-x_{a}) \unit{1}$ where $x_{a} \in \{0,1,2\}$. Therefore 
    \[
        \eta \unit{1} =  \eta x_a \unit{1} + \eta (1-x_{a}) \unit{1} \wtransit{x_a \cdot \{t \} + \eta \cdot \{t'\}} \eta \unit{v}
    \]
    This again contradicts \cref{lem:imbalanced-on-silent} because the right-hand side only consists of a single state and cannot be perfectly balanced due to $\eta > 0$.
 \end{proof}

\begin{lemma}  
\label{lem:k3noa}
    Let $m,C_{2\HC}, C_{term}$ and $t = \unit{a} + \unit{b} - 2\unit{1}$ be defined as in \cref{lemma:k3-initial-transition}.
    Then, it must hold that $C_{term}(a) = 0$.
\end{lemma}

\begin{proof}
    We abbreviate $S:= \tsupp{C_{term}}$ and first consider the transition $t_a$ of two state $a$ agents interacting. It has form $t_a = \unit{x} + \unit{y} - 2\unit{a}$ for some $x,y \in [s]$. We will show that $t_a = \zero$, implied by $x=y=a$ and meaning that the transition has no meaningful effect. To do so, we assume otherwise and show that this will  contradicts \cref{lem:imbalanced-on-silent}.
    Per \cref{lemma:k3-initial-transition}, the 5 states of our protocol must be partitioned into $\{1,a\}$ and $S$ with $|S| = 3,b \in S$.

    Under this assumption, we consider all possible cases: (1) $x=a$ and $y =1$, (2) $x=a$ and $y \in S$, (3) $y=a$ and $x=1$, (4) $y=a$ and $x \in S$, (5) $x \neq a$ and $y \neq a$. In case (1) $t_a = \unit{1} -\unit{a}$.  Per definition of $t$, we have $\unit{1} + t + t_a = \unit{b}$. In other words, 
    \[
        \unit{1} \wtransit{\{t,t_a\}} \unit{b}
    \]
    Per \cref{lemma:k3-initial-transition} it holds that $b \in S$. Hence, the right-hand state only has states $S$ and is not perfectly balanced, since it consists only of a single state. \cref{lem:imbalanced-on-silent} yields a contradiction. In case (2), we have $t_a = \unit{y} - \unit{a}$. Therefore $2 \unit{1} \wtransit{\{t,t_a\}} \unit{b} + \unit{y}$. Since $y,b \in S$, the resulting configuration only has states in $S$ and is not perfectly balanced. \cref{lem:imbalanced-on-silent} again yields a contradiction.
    Case (3) and (4) are symmetric and follow by exchanging $x$ and $y$.
    In the last case (5), we know $x \neq a,y\neq a$. We need to further distinguish: (5a) $y=1$ and $x \neq 1$, (5b) $y \neq 1$ and $x=1$, (5c), $y = 1$ and $x=1$, (5d), $y \neq 1$ and $x \neq 1$.
    In (5a), we have $t_a = \unit{1} + \unit{x}-2\unit{a}$ therefore $3\unit{1} \wtransit{\{t,t,t_a\}} \unit{x} + 2\unit{b}$. In the current case, $x \not \in \{1,a\}$, hence it must be one of the three states in $S$ (see \cref{lemma:k3-initial-transition}). This configuration consists of at most two states and three agents, hence, it cannot be perfectly balanced. \cref{lem:imbalanced-on-silent} again yields a contradiction. Case (5b) is symmetric and follows from exchanging $y$ and $x$. In case (5c), we have $t_{a} = 2\unit{1} - 2\unit{a}$. Hence, $2 \unit{1} \wtransit{\{t,t,t_a\}} 2\unit{b}$. The right-hand side is again imbalanced and \cref{lem:imbalanced-on-silent} yields a contradiction.
    In the remaining case (5d), we have $y,x \in S$ and $4\unit{1} \transit{\{t,t\}}2\unit{a} + 2\unit{b} \transit{\{t_a\}} \unit{x} + \unit{y} + 2\unit{b}$. Because $b \in S$ (see \cref{lemma:k3-initial-transition}), the right-hand side only has states in $S$. It consists of 4 agents and cannot be perfectly balanced. Therefore, \cref{lem:imbalanced-on-silent} again implies a contradiction.

    \medskip

   Hence, we showed that all cases beside $t_a = \zero$ lead to the protocol being incorrect.
   Suppose, towards a contradiction, that $C_{term}(a) > 0$. Since $a \not \in S$, it must hold that $C_{term}(a) = 1$.
   Let $\lambda \in \N$. Then,
   \[
        m\unit{1} + 2\lambda\unit{1} \transit{*} C_{term} + 2\lambda \unit{1} \transit{\lambda \cdot \{t\}} C_{term} + \lambda \unit{a} + \lambda \unit{b} =: D'
   \]
    Because $b \in S$ implies $C_{term}(b) \geq 2$ and we assume $C_{term}(a)>0$, it holds that $\supp{C_{term}} = \supp{D}$.
    Additionally, the only transition that is admissible in $D'$ but not $C_{term}$ is $t_a$, taking $(a,a)$ as input. However, $t_a = \zero$ as established earlier. 
    Because $C_{term}$ is terminal, there must be a weakly fair schedule in which $C_{term}$ appears infinitely many times. Similar as in the proof of  \cref{lem:terminal-preservence} this schedule can be extended to sometimes include agents from $\lambda \unit{a} + \lambda \unit{b}$. Furthermore, the $\lambda \unit{a}$ agents perform interaction as in a complete graph. This way, a weakly fair schedule is established for which $D'$ is terminal. Hence $D'$ must also be output-stable.
    Because $C_{term}$ is terminal it must be $\Delta$-balanced. Setting $\lambda = 2\Delta + 1$, it follows that $D'$ cannot be $\Delta$-balanced.
    Since $D'$ is a reachable, output-stable and imbalanced configuration, this contradicts the protocols correctness.
\end{proof}

\begin{proof}[Proof of \cref{thm:k-part-k3}]
    By \cref{thm:k-partitioning} no silent protocol can solve the problem with less than $2k-1=2 \cdot 3 - 1 = 5$ states. In the following, we assume that there exists a protocol $\mathcal{P}$ that can silently solve $3$-partitioning with $\Delta$-balance using $5$ states. Fix such a protocol.
    It must follow the guarantees of \cref{lemma:k3-initial-transition,lem:k3noa}. Assume we choose a large enough initial population size $m$ with $m \bmod 3 = 2$ to fulfill the lemmas requirement. The statements establishes $m \unit{1} \transit{*}C_{2\HC} \transit{*} C_{term}$ and various constraints involving $S= \tsupp{C_{term}}$ and the initial transition $\delta(1,1) = (a,b)$. 
    By \cref{lemma:k3-initial-transition}, $S$ does not contain  $\{1,a\}$. Furthermore, we have $C_{term}(a) = 0$. Hence, $C_{term}$ contains no agents in state $a$ and at most one agent in state $1$.
    That is, $C_{term} = E + \eta \cdot \unit{1}$ for some $\eta \in \{0,1\}$ and $E$ that consists only of states in $S$. Let $\alpha$ denote the set of transitions that led to $C_{term}$, i.e., $m\unit{1} \transit{\alpha} C_{term}$. This implies that $C_{term} = m \unit{1} + \sum_{t \in \alpha} t = E + \eta \unit{1}$. Per definition of potential reachability (see \cref{def:weak-reachability}), we have that 
    \[
        m \unit{1} - \eta \unit{1} \wtransit{\alpha} E.
    \]
    $E$ must be perfectly balanced by \cref{lem:imbalanced-on-silent}.
    However, $E$ consists of $(m-\eta)$ agents. For $E$ to be perfectly balanced it must hold that $(m-\eta) \bmod 3 = 0$. Hence, $m \bmod 3 = \eta \bmod 3$. However, since $m \bmod 3 = 2$ per initial assumption and $\eta \in \{0,1\}$ this is impossible.
\end{proof}

\section{Usage of Generative AI}
\label{sec:usage-ai}

The initial ideas underlying the analysis were developed through discussions with ChatGPT Astra 6.0-6.2. 
Initial proof ideas were the result of a prompt in which we asked the AI to generalize the $k$-threshold lower-bound proof of Kozachinsky~\cite{DBLP:conf/csr/Kozachinskiy22}, which is limited to protocols following a certain property called one-aware. To that end, we supplied the AI with the notion of two-support and first asked for a generalization to silent protocols, which make a stronger assumption on stabilization than output-stable protocols.
The proof supplied by the AI~\cite{chatgpt-archive} was quite technical and relied on advanced concepts related to linear algebra. We  subsequently developed and reformulated the arguments in terms of configurations, reachability relationships, transition multisets, decomposition and pumping, with the aim of making the proofs accessible to the population-protocol community. Further examination highlighted the connections to the work of Czerner, Esparza, and Leroux~\cite{CEL2023}, which are acknowledged and described in \cref{sec:relation-to-czerner}. 
Additionally, we observed that the approach supplied by the AI can be extended to cover protocols that are not required to converge silently,  effectively by allowing silent configurations to be exchanged with terminal configurations.

We then investigated an extension of our solution to the $k$-partitioning problem and attached a draft of our in-progress paper to the prompt~\cite{chatgpt-archive}. While the AI again came up with an initial analysis sketch, it was again deeply rooted in linear algebra and, in our opinion, difficult to follow. We then reformulated the proofs in terms of our notions used in the analysis of the $k$-threshold problem.
We also used Chat GPT Astra to investigate our proofs for  possible errors and opportunities for simplifications. We then  prepared and revised the manuscript, assessed the suggestions and made the final mathematical and editorial decisions.

\section{Conclusion}
\label{sec:conclusion}

This work initiates the study of state lower bounds under the weakly fair scheduler, with the aim of improving our understanding of state complexity and resolving several open questions from the literature.
We derive a general lower bound technique and obtain new tight results for two different problems, threshold and partitioning.
By doing so, we demonstrate for the first time an exponential separation in state complexity between the two standard adversarial schedulers, globally fair and weakly fair.
We anticipate that the most pressing questions are to derive tight lower bounds for the plurality consensus problem, to find new lower bound techniques, and whether techniques that do not rely on indistinguishability arguments can be efficient.

\bibliographystyle{plainurl} 
\bibliography{references}

\appendix
\crefalias{section}{appendix}

\section{State Lower Bounds Under Assumptions on the Stabilized Configurations}
\label{app:simple-state-lower-bounds}

In this section, we show that the lower-bounds of this paper can be obtained with significantly simpler proofs at the expanse of additional constraints on the considered protocols.

We first restate a result of~\cite{DBLP:conf/csr/Kozachinskiy22} (which is an improvement of~\cite{BEJ2018}):
\begin{theorem}[Kozachinskiy 2022]
  \label{thm:1-aware-lower-bound}
  Consider a protocol with state space $Q$ solving the $k$-threshold against a weakly fair scheduler.
  Assume that there exists a subset of states $Q_1 \subseteq Q$ with the property that a state of $Q_1$ appears in an execution if and only if the population contains $k$ agents or more.
  Then the protocol has at least $\log_2 k$ states.
\end{theorem}

This property is called $1$-aware by Blondin et al~\cite{BEJ2018}.
As it turns out, it is non-trivial to imagine a protocol solving $k$-threshold which is not $1$-aware.
Reason is, a protocol which ``counts'' the number of agents naturally comes with a state with value $k$ meaning that $k$ agents were counted so far, implying that the population contains $k$ agents or more.

\begin{proof}[Proof of \cref{thm:1-aware-lower-bound}]
  We consider a $1$-aware protocol which solves the $k$-threshold problem against a weakly fair scheduler.
  We call $Q$ its set of states, $q_{\text{init}}$ is its initial state and $\delta$ is its state transition function, we call $Q_1 \subseteq Q$ the set of states which appear in an execution if and only if the population contains $k$ agents or more.
  Let $C$ be a configuration and let $q \in Q$ be a state, we say that $q$ can occur from $C$ if there exists a configuration $D$ such that (1) $C \transit{*} D$ and (2) $q \in D$.

  For $q \in Q$, let $f(q)$ be the minimal number of agents $n$ such that $q$ can occur from $I_n$, the initial population with $n$ agents.
  If there is no such $n$, set $f(q) = + \infty$.
  We call $f(Q)$ the set of values taken by $f$ over $q$.
  We note that $1 = f(q_{\text{init}})$ and thus $1 \in f(Q)$.
  Also, by definition of $1$-awareness, there exists a state $q \in Q_1$ which can occur from $I_k$, but not from $I_n$ with $n < k$; we therefore have that $k \in f(Q)$.

  We will now show that there are at least $\log_2 k$ elements in $f(Q)$, thus proving that there are at least $\log_2 k$ states in $Q$.
  To do this, we will show that the gaps in $f(Q)$ are large.
  We call $q_1, q_2 \dots q_{b}$ states of $Q$ such that $1 = f(q_1) < f(q_2) < \dots < f(q_{b}) = k$ are sorted in increasing order, $f(q_1) = 1$ and $f(q_b) = k$.
  If multiple states have the same $f(.)$ value, we take one which can be obtained with the fewest interactions starting from the corresponding initial configuration.
  We show that for all $j \in [1, b-1]$, it holds $f(q_{j+1}) \le 2 f(q_{j})$.
  To see this, let $m$ be the minimal number of interactions such that, starting from the initial population with $f(q_{j+1})$ agents, the state $q_{j+1}$ appears.
  Consider the interaction right before $q_{j+1}$ appears, and call $s_1$ and $s_2$ the two states that interacted to obtain $q_{j+1}$.
  Since $s_1$ and $s_2$ can appear with $f(q_{j+1})$ agents, we thus have that $f(s_1) \le f(q_{j+1})$ and $f(s_2) \le f(q_{j+1})$.
  In turn, $s_1$ and $s_2$ can appear in strictly less than $m$ interactions, the previous inequalities are therefore strict since we chose $q_{j+1}$ such that it appears with the smallest number of interactions: $f(s_1) < f(q_{j+1})$ and $f(s_2) < f(q_{j+1})$.
  As a result, $s_1$ and $s_2$ have $f(.)$ values no greater than the predecessor of $q_{j+1}$: $f(s_1) \le f(q_{j})$ and $f(s_2) \le f(q_{j})$.
  At the same time, we saw that it is possible to obtain state $q_{j+1}$ with $f(s_1) + f(s_2)$ agents by constructing $s_1$ and $s_2$ in isolation and then make them interact; it therefore holds that $f(q_{j+1}) \le f(s_1) + f(s_2)$.
  We conclude the proof by gathering all the previous inequalities:
  \begin{align*}
    f(q_{j+1}) \le f(s_1) + f(s_2) \le 2 \cdot f(q_{j})
  \end{align*}
  We just proved that, for all $j \in [1, b - 1]$, we have
  \begin{align*}
    f(q_{j+1}) \le 2 \cdot f(q_{j})
  \end{align*}
  Multiplying all those inequalities gives:
  \begin{align*}
    k = f(q_{b}) \le 2^{b-1} \cdot f(q_{1}) = 2^{b-1}
  \end{align*}
  Hence $|f(Q)| \ge b \ge \log_{2}(d) + 1$
\end{proof}

For $k$-partitioning, we prove a $2k - 2$ state lower-bound when assuming a precise condition on the stabilized configuration.
Our assumption is quite strong, as it assumes between others that all states must be present in a final configuration --- this assumption is valid for the tree-based protocol for instance (all states are present for $2k-1$ agents in the population), but there exists other protocols that use ``helper states'' which are never part of the final configuration and only ensure that the protocol does not fail on the way.

\begin{theorem}[Lower Bound for Partitioning under Additional Assumptions]
  \label{thm:lb-partitioning-additional-assumptions}
  Consider a protocol solving the $k$ partitioning problem against a weakly fair scheduler.
  We assume the following: for a starting configuration with $2k-1$ agents, there exists an execution leading to a configuration where (1) no interaction can change the agent's states, and (2) all states are present.
  Then the protocol uses $2k-1$ states or more.
\end{theorem}

\begin{proof}
  We prove the result by contradiction: assume that a protocol as described in the claim uses a set of states $Q$ with $|Q| < 2k-1$.
  Then consider a population with $2k-1$ agents which stabilizes to a configuration where all states are present and no meaningful interaction happens anymore.
  In this configuration, $k-1$ colors are output by exactly two agents each, and one color is output by exactly one agent.
  Let $Q_1 \subset Q$ be the set of states that output those $k-1$ colors output by two agents.
  As two states with different outputs must be different, it holds that $|Q_1| < |Q|$ and thus $|Q_1| \le 2k - 3$.
  By a pigeonhole argument, there exists a color which is the output of two agents with the same state, let $q$ be that state.
  As we assumed that no meaningful interaction can happen, we deduce that $q$ is fully neutral in the protocol: it interacts neither with other states (as the configuration contains all states) nor with itself (as there are at least two agents with state $q$).

  We consider another execution with $k (2k-1)$ agents.
  We first divide the population into $k$ sub-population of size $2k-1$ and apply the same execution as above on each sub-population.
  We then merge all sub-populations into a weakly fair scheduler.
  Before merging the sub-populations, there are at least $2k$ agents with state $q$.
  As we saw that $q$ is fully neutral, there will be also at least $2k$ agents with state $q$ in any continuation of the schedule after the merge.
  Since each color should be output by exactly $2k-1$ agents, the protocol is not correct.
\end{proof}

\section{Auxiliary Linear Algebra Resuls}
\label{app:aux-linear-algebra-results}

\begin{lemma}[Vector Partitioning]
\label{lem:vector-partitioning}
    Consider a multiset $V = \{v_1,v_2, ...,v_\ell\} \subseteq \Z^{d}$ of $\ell$ integer vectors of dimension $d$. Let $v=\sum_{i=1}^{k} v_i$ and $M = \max_{i=1}^{k}\{\norm{v_i}\}$. Assume the set fulfills  
    \begin{enumerate}
        \item $v(1) \leq 0$ as well as $v(i) \geq 0$ for $2 \leq i \leq d$, and 
        \item $\vsum{v} = 0$
    \end{enumerate}
    If $\ell > 9^{d \cdot \max\{M,2\}}$, then $V$ can be partitioned into strict submultisets $V_1,V_2 \subset V$ with $V_1 \uplus V_2 = V$ such that for $w_1 := \sum_{v \in V_1}v$ and $w_2 := \sum_{v \in V_2}v$ it holds that
    \begin{enumerate}
        \item $w_j(1) \leq 0$ as well as $w_j(i)\geq 0$ for $2 \leq i \leq d$ and $j \in \{1,2\}$, and 
        \item $\vsum{w_j} = 0$ for $j \in \{1,2\}$.
    \end{enumerate}
\end{lemma}
\begin{proof}
    Since $\vsum{v}=0$, there is a $z \in \N$ with $z = -v(1) = \sum_{i=2}^{d}v(i)$. We would like to apply Steinitz Lemma (see \cref{lem:steinitz}), which would require $z=0$. To circumvent this requirement, we artificially extend $V$. That is, for each coordinate $q\in \N,q\geq 2$, such that $v(q) > 0$ we add $v(q)$ many vectors $b_q \in \{-1,0,1\}^d$ such that 
    \[
        b_q = \unit{1} - \unit{q}.
    \]
    Let this multiset of artificial vectors be called $B$ and let $V' = V\uplus B$. By construction we now have $ v' = v + \sum_{b \in B} b = \zero$. Later in the proof, we need to track whether a vector in $V'$ stems from $V$ or $B$. To that end, for  $v' \in V$, we define $r(v')=V$ or $r(v')=B$ denoting the set $v'$ originated from.

    We now apply Steinitz Lemma to $V'$. Since $\norm{b}=2$ for $b \in B$, the extended set of vectors has norm $M'=\max_{v'\in V'} \norm{v'} = \max\{M,2\}$. \cref{lem:steinitz} implies that $V'$ can be arranged in an order $(v'_1,v'_2,....,v'_{\ell+z})$ that the partial sums $w_i=\sum_{j=1}^{i} v'_i$ have $\norm{w_i} \leq d M'$ for each $1 \leq i \leq \ell+z$.

    This bound on $\norm{w_i}$ implies by \cref{lem:l1ball} that each of the partial sums can take one of $9^{dM'}$ possible values. Therefore, by the pidgeonhole principle, if $\ell+z \geq \ell > 9^{dM'}$, there must be two distinct partial sums with the same value. Let them be $w_{k}$ and $w_{k+h}$ for some $1 \leq k <\ell+z$ and $h>0$. Since $w_{k} = w_{k+h}$, it follows that the multiset $I_1=\{v'_{k+1},v'_{k+2},...,v'_{k+h}\}$ has $\sum_{v' \in I_1} v' = \zero$.

    Ideally, we would like to select these vectors as $V_1$. However, some of them might be the artificially introduced vectors in $B$. We remove such vectors from our selection. That is, we set $V_1 = \{v' \in I_1 ~|~ r(v') = V\}$. Let $B_1 = \{v' \in I_1 ~|~ r(v') =B\} \subseteq B$ denote the remaining vectors.
    First, observe that $V_1$ cannot be empty because $I_1$ is not empty and this would imply $I_1 = B_1 \subseteq B$. Hence, each vector in $I_1$ would have $1$ as first coordinate and therefore $\sum_{v' \in I_1} v' \neq \zero$, which is a contradiction.
    Second, because 
    \[
        w_1 = \sum_{v \in V_1} v = \sum_{v' \in V'} v' - \sum_{b \in B_1} = \zero - \sum_{b \in B_1} b, 
    \] it follows from the definition of vectors in $B_1 \subseteq B$ that $w_1(1) \leq 0$  and $w_1(q) \geq 0$ for $q\geq2$. As the subtraction of each $b \in B_1$ equally removes $1$ from the first coordinate and adds $1$ to another it must also hold that $\vsum{w_1} = 0$. Hence, our selection of $V_1$ fulfills all requirements of the lemma.

    The set $V_2$ is constructed in a symmetric manner. Because $v'_{k+1} + v'_{k+2}+ ... + v'_{k+h} = \zero$ and $v' = \sum_{v' \in V'} v' = \zero$. It must also hold that the complement $I_2 = V' \setminus \{v'_{k+1}, v'_{k+2}, ..., v'_{k+h}\}$ sums to $\zero$. 
    Note that $I_2$ cannot be empty, because $v_1' \in I_2$ due to $k \geq1$. We then repeat the argument in the above paragraph to construct $V_2$ and the result follows.
\end{proof}

\begin{lemma}
\label{lem:l1ball}
    The number of integer vectors $v \in \Z^d$  in an $\ell_1$-ball of radius $r \in \N, r \geq d,$ centered at $\zero$ is at most $9^r$. In other words, $B :=|\{v \in \N^d: \norm{v} \leq r\}| \leq 9^r$.  
\end{lemma}
\begin{proof}
    We consider the number of vectors $v \in \mathbb{Z}^d$ that have $\norm{v} = j \geq 1$ and exactly $k \geq 1$ non-zero coordinates. We have ${d \choose k}$ selections for the non-zero coordinates, each with $2^k$ different sign assignments. These $k$ coordinates must sum to $j$, there are ${j-1 \choose k-1}$ ways to distribute $j$ among them. Hence, for $B_j$ the number of vectors with $\norm{v}=j$, we get
    \[
        B_j = \sum_{k=1}^{\min(d,j)} 2^k {d \choose k} {j-1 \choose k-1}
    \]
    We sum this for $j \in [r]$ and from Pascal's triangle we have $\sum_{j=k}^{r} {j-1 \choose k-1} = {r \choose k}$. Therefore
    \[
         \sum_{j=1}^{r} B_j = \sum_{j=1}^{r} \sum_{k=1}^{\min(d,j)} 2^k {d \choose k} {j-1 \choose k-1} = \sum_{k=1}^{\min (d,r)} 2^k {d \choose k} \sum_{j=k}^{r} {j-1 \choose k-1} = \sum_{k=1}^{d} 2^k {d \choose k} {r \choose k}.
    \]
    Next, we account for the $\zero$ vector, crudely use that $r \geq d$, and in the second step use  Vandermonde's convolution formula to deduce $\sum_{k=0}^{r} {r \choose k}^2 = {2r \choose r}$
    \[
        B \leq  1 + \sum_{k=1}^{r} 2^k {r \choose k}^2 \leq 1 + 2^r {2r \choose r} 
    \]
    Since ${2r \choose r} \leq 2^{2r}$, it follows that $B \leq 1 +  2^r2^{2r}= 1 + 8^r \leq 9^r$.
\end{proof}

\begin{lemma}[Steinitz Lemma~\cite{steinitz-origin}]
\label{lem:steinitz}
    Let $V = \{v_1, v_2, ... ,v_\ell\} \subseteq \R^d$ be a multiset of vectors, such that $v = \sum_{i=1}^{\ell} v_i = \zero$. These vectors can be arranged using a permutation $\pi:\ell \rightarrow\ell$ such that
    \[
        w_j := \sum_{i=1}^{j} v_{\pi(i)} \quad \text{has} \quad \norm{w_j} \leq d \cdot \max_{v\in V} \{\norm{v_1},\norm{v_2},...,\norm{v_\ell},1\} \quad \text{for all $j$, $1\leq j \leq \ell$}
    \]
\end{lemma}
\begin{proof}
    Follows from an application of Steinitz Lemma~\cite{steinitz-origin}. A convenient formulation is given in~\cite{steinitz}. The authors show that, if $\norm{v_i} \leq 1$ for all $1 \leq i \leq \ell$, then $\norm{w_j} \leq d$ for all $1 \leq j \leq \ell$. If some $v_i$ has larger norm, we first normalize all vectors by dividing all coordinates by $\max_{v\in V}\norm{v}$. Applying the lemma to the normalized vectors and then rescaling yields the desired bound on the partial sums.
\end{proof}

\end{document}